\documentclass[12pt]{article}
\usepackage[utf8]{inputenc}
\usepackage[T1]{fontenc}
\usepackage{lmodern,microtype}
\usepackage{amsmath,amssymb,amsthm,mathtools,bm}
\usepackage{booktabs,array,placeins,graphicx}
\usepackage{setspace,needspace,titling,abstract,enumitem}
\usepackage[authoryear]{natbib}
\usepackage{xcolor}
\usepackage[colorlinks=true,linkcolor=black,citecolor=black,urlcolor=black,
 filecolor=black,bookmarksnumbered=true]{hyperref}
\usepackage{bookmark}
\hypersetup{pdftitle={Empirical Processes for Two-Way Clustered Panels with Serial Dependence: A Stochastic Dominance Application},
 pdfkeywords={two-way clustering, empirical processes, serial dependence, wild bootstrap, stochastic dominance}}

\allowdisplaybreaks[4]
\renewcommand{\arraystretch}{1.25}
\setlist[enumerate]{topsep=3pt,itemsep=3pt,parsep=0pt,leftmargin=2.2em,label=(\roman*)}
\newtheorem{theorem}{Theorem}
\newtheorem{corollary}{Corollary}
\newtheorem{proposition}{Proposition}
\newtheorem{lemma}{Lemma}[section]
\theoremstyle{plain}
\newtheorem{assumption}{Assumption}
\theoremstyle{definition}
\newtheorem{example}{Example}

\newcommand{\E}{\mathbb E}
\newcommand{\PP}{\mathbb P}
\newcommand{\R}{\mathbb R}
\newcommand{\1}{\mathbf 1}
\newcommand{\F}{\mathcal F}
\newcommand{\B}{\mathcal B}
\newcommand{\G}{\mathbb G}
\newcommand{\eps}{\varepsilon}
\newcommand{\V}{\operatorname{Var}}
\newcommand{\cov}{\operatorname{Cov}}
\newcommand{\Op}{O_p}
\newcommand{\op}{o_p}
\newcommand{\norm}[1]{\lVert#1\rVert}
\newcommand{\nk}[1]{\norm{#1}_{\F}}
\newcommand{\hin}{\widehat s}
\newcommand{\lt}{\ell_n}
\newcommand{\scale}{\sqrt{NT}}
\newcommand{\pstar}{\PP^*}
\newcommand{\estar}{\E^*}
\newcommand{\fb}{\bar f}

\newcommand{\tight}{\setlength{\abovedisplayskip}{7pt plus 2pt minus 2pt}\setlength{\belowdisplayskip}{7pt plus 2pt minus 2pt}\setlength{\abovedisplayshortskip}{3pt}\setlength{\belowdisplayshortskip}{5pt}}
\AtBeginDocument{\tight}
\newcommand{\ourtitle}{Empirical Processes for Two-Way Clustered Panels\\with Serial Dependence:\\A Stochastic Dominance Application}
\title{\fontsize{16}{19}\selectfont\bfseries\ourtitle}
\renewcommand{\and}{\unskip\hspace{0.8em}\ignorespaces}
\ifdefined\blindreview
\author{}\date{}
\else
\hypersetup{pdfauthor={Ulrich Hounyo, Jiahao Lin, Xiaojun Song}}
\author{%
{ {Ulrich Hounyo}}\thanks{Department of Economics, University at Albany-State University of New York, Albany, NY 12222, United States. E-mail: \texttt{khounyo@albany.edu}.}
\and
{ {Jiahao Lin}}\thanks{School of Digital Economy and Management, Fuyao University of Science and Technology, Fuzhou, 350109, China. E-mail: \texttt{jhlin@fyust.edu.cn}.}
\and
{ {Xiaojun Song}}\thanks{Guanghua School of Management, Peking University, Beijing, China. E-mail: \texttt{sxj@gsm.pku.edu.cn}.}}
\date{December 29, 2026}
\fi
\begin{document}
\setlength{\droptitle}{-4em}
\setstretch{1.35}
\maketitle
\vspace{-2em}
\pdfbookmark[1]{Abstract}{abstract}
\begin{abstract}
We study the empirical process for two-way clustered panels with
serially dependent common and idiosyncratic shocks. We derive the
joint limit of the unit projection, time projection and residual
process at their respective rates and establish a uniform wild
bootstrap approximation. Gaussian approximation holds if and only
if the fourth cumulants of the scaled increments vanish uniformly.
Under this condition and a variance lower bound, the coverage of a
band based on a corrected covariance kernel converges uniformly to
its nominal level. A second band guarantees at least nominal
asymptotic coverage uniformly over the full model and is uniformly
exact under nondegeneracy. For first- and second-order stochastic
dominance, we bound the probability of falsely reporting a violation
at any threshold, even when dominance fails elsewhere.
\end{abstract}

\newpage

\setstretch{1.8}
\section{Introduction}\label{sec:intro}

We study the empirical process of a two-way clustered panel in which
both common and idiosyncratic shocks may be serially dependent.
We decompose the sampling error of each panel average into a unit
projection, a time projection and a residual. When the two
projections vanish, the residual determines the limiting distribution.
Even in this case, independent cell shocks can give a Gaussian limit
whereas an interaction between unit and time effects can give a
product of Gaussian variables.

We derive the joint limit of all three processes at their respective
rates. A wild bootstrap reuses the unit and time weights in the
residual draw. This preserves the dependence between averages
that converge at different rates. When the projections are small,
an approximation that is accurate for each component at its own
rate can still be inadequate for inference on their sum.

We show that the sum admits a Gaussian approximation if and only
if the fourth cumulants of its scaled increments vanish uniformly.
The same condition characterizes consistency of the covariance
estimator obtained by correcting for double counting of the
residual. Under this condition, the resulting simultaneous band
is uniformly asymptotically exact if at least one scaled coordinate
has variance bounded away from zero. 

A second band guarantees at least nominal asymptotic coverage
uniformly over the model. It uses the linear bootstrap when the
estimated projections are large and separate bounds on the three
components otherwise. Under nondegeneracy the linear bootstrap
is selected with probability tending to one and coverage is uniformly
exact. With weak projections, the separate bounds can substantially
reduce power.

For paired outcomes, we use the bands to test first- and
second-order stochastic dominance. Each test reports the
thresholds at which the lower confidence bound is positive.
We show a uniform asymptotic bound on the
probability of even one false report. The bound applies even
when the dominance inequality fails at other thresholds.

Our process results extend the analysis of exchangeable arrays in
\citet*{DDG} to panels with serial dependence. They draw on the
empirical process theory of \citet*{DMR} for absolutely regular
sequences. \citet*{CHS}, \citet*{chen2023fixed}, \citet{juodis2021shock}, and \citet{HL,hounyo2026wild} study finite-dimensional
inference with serially correlated time effects. Related work considers
high-dimensional arrays \citep{CKS}, simultaneous inference for
causal functions \citep{LLS} and degeneracy in dyadic density
estimation \citep{CFU}.

For panel means, \citet{Menzel} studies the difficulty of estimating
the sampling distribution near degeneracy. \citet*{DDG26} develop
analytic inference for finite-dimensional means under two-way
clustering. \citet*{HLSW} obtain uniformly exact inference by
averaging over random matchings, with a slower rate under degeneracy.
\citet{HL2} develop a conservative bootstrap for a panel mean with
spatially and serially dependent effects. Our setting allows a
single shock to enter a first-order projection at one threshold
and an interaction at another. The proofs are in the Supplementary
Appendix.

\section{Empirical processes for two-way clustered panels}\label{sec:process}

\subsection{Sampling and projections}

For $N$ units observed over $T$ dates, let $f_{it}=f(Z_{it})$,
$Pf=\E f_{11}$ and $\fb=(NT)^{-1}\sum_{i,t} f_{it}$. We study
$\fb-Pf$ over a class $\F$ of functions. For example,
$f_x(z)=\1\{z\le x\}$ yields the empirical distribution function,
and $f_u(z)=u'z$ with $\|u\|_2\le1$ gives all unit-ball contrasts
of a vector mean.

\begin{assumption}[Sampling]\label{a:sample}
For a measurable function $\tau$,
\begin{equation}\label{eq:model}
 Z_{it}=\tau(U_i,\Gamma_t,\eps_{it}).
\end{equation}
The $U_i$ are i.i.d. and the paths $(\eps_{it})_{t\in\mathbb Z}$
are i.i.d.\ across units. These two collections and the common
process $(\Gamma_t)_{t\in\mathbb Z}$ are mutually independent and
take values in standard Borel spaces. The processes $(\Gamma_t)$
and $(\eps_{1t})$ are strictly stationary and absolutely regular,
with $\beta_\Gamma(k)+\beta_\eps(k)\le C\exp(-ck)$ for $k\ge1$
and some $C,c>0$. As $n=\min(N,T)\to\infty$, $N/T$ stays in a compact
subset of $(0,\infty)$.
\end{assumption}

Serial dependence in $\Gamma_t$ can link different units at
different dates. The sampling model of \citet{CHS} takes $\eps_{it}$ to be i.i.d.\ across units
and dates. Assumption~\ref{a:sample} further allows serial dependence in
$\eps_{it}$ within each unit.

\begin{assumption}[Function class]\label{a:vc}
The class $\F$ is pointwise measurable, contains zero and
satisfies $\sup_{f\in\F}|f(z)|\le1$ for every $z$. For some $A,v>0$ and every probability measure $Q$,
\(
 N(\delta,\F,L^2(Q))\le (A/\delta)^v,\  0<\delta\le1 .
\)
\end{assumption}

For scores in arbitrary units, set
$M=\sup_{f\in\F,z\in\mathcal Z}|f(z)|$ on the prespecified observation
domain $\mathcal Z$. If $0<M<\infty$, use $f/M$ throughout and
multiply the band endpoints by $M$. This makes the selection rule
in Section~\ref{sec:band} invariant to a common change of units.
If $M=0$, the band is $\{0\}$. We work with normalized scores below.

Write
$\|X\|_\B=\sup_{f\in\B}|X(f)|$, $\|f\|_2=(Pf^2)^{1/2}$ and
$\rho(f,g)=\|f-g\|_2$. For latent variables the norm uses the
corresponding marginal law. We follow the outer probability conventions
of \citet{VW}. In uniform statements $P$ denotes the sampling law,
and $\PP_P$ its probability measure. The law, $\tau$ and $\F$ may
vary with $N,T$ subject to common bounds.

Define the unit projection, time projection and residual by
\begin{align}
 a_i(f)&=\E(f_{it}\mid U_i)-Pf,\qquad
 d_t(f)=\E(f_{it}\mid\Gamma_t)-Pf,\label{eq:projs}\\
 w_{it}(f)&=f_{it}-Pf-a_i(f)-d_t(f).\nonumber
\end{align}
We call $f$ degenerate if both projections vanish almost surely.
With bars denoting averages, let
\begin{equation}\label{eq:sum}
 S=\scale(\fb-Pf)=A+D+W,\qquad
 (A,D,W)=\scale(\bar a,\bar d,\bar w).
\end{equation}
The three processes are pairwise uncorrelated. Moreover, residuals
in different rows are uncorrelated at every lag.

Write $K_a(f,g)=\E[a_1(f)a_1(g)]$. For a stationary series $x_t$
indexed by $f$, let $K_x(f,g)=\sum_{k\in\mathbb Z}
\cov(x_0(f),x_k(g))$ and let $K_{x,T}$ weight the covariance at lag $k$
by $(1-|k|/T)_+$. The mixing bounds imply absolute summability
for $d_t$ and, by conditioning on $U_1$, for $w_{1t}$. Hence
\begin{equation}\label{eq:cov}
 K:=\cov(S)=T K_a+N K_{d,T}+K_{w_1,T}.
\end{equation}

\subsection{Joint convergence}

For a process $X$ on $\F$, write
$\omega_\delta(X)=\sup_{\rho(f,g)\le\delta}|X(f)-X(g)|$.

\begin{theorem}[Uniform bounds and weak convergence]\label{t:ep}
Under Assumptions~\ref{a:sample} and~\ref{a:vc}, uniformly over
the admissible laws,
\begin{align*}
 \E\sup_{f\in\F}|\fb-Pf|\lesssim N^{-1/2}+T^{-1/2},\qquad \E\sup_{f\in\F}|\fb-Pf-\bar a(f)-\bar d(f)|\lesssim (NT)^{-1/2}.
\end{align*}
For $X\in\{\sqrt N\,\bar a,\sqrt T\,\bar d,W\}$ and $\epsilon>0$, 
\(
 \lim_{\delta\downarrow0}\limsup_{n\to\infty}\sup_P
 \PP_P\{\omega_\delta(X)>\epsilon\}=0 .
\)
If the law of the latent variables, $\tau$ and $\F$ are fixed and
$N/T\to\lambda\in(0,\infty)$, then
\begin{equation}\label{eq:fclt}
 \sqrt N(\fb-Pf)\ \Rightarrow\ \G_a+\sqrt\lambda\,\G_d
 \qquad\text{in }\ell^\infty(\F),
\end{equation}
where $\G_a$ and $\G_d$ are independent centered Gaussian processes
with kernels $K_a$ and $K_d$.
\end{theorem}

For a degenerate function the limit in \eqref{eq:fclt} is zero.
To study the residual at rate $\scale$, decompose it into
\[
 v_f(U_i,\Gamma_t)=\E[w_{it}(f)\mid U_i,\Gamma_t],
 \qquad e_{it}(f)=w_{it}(f)-v_f(U_i,\Gamma_t).
\]
If $v_f(u,z)=p(u)q(z)$ with centered factors, its normalized
average is $(\sqrt N\,\bar p)(\sqrt T\,\bar q)$. This product
explains how a non-Gaussian limit arises.

Let $\mathbb U$ and $\mathbb V$ be independent centered Gaussian
linear maps on bounded centered functions of $U_i$ and $\Gamma_t$,
with covariance forms given by the unit covariance and long-run
time covariance, respectively. For a finite sum of products put
$\mathcal I(\sum_j p_jq_j)=\sum_j\mathbb U(p_j)\mathbb V(q_j)$.
For general $v_f$ take the mean-square limit along uniformly bounded,
separately centered step approximations in $L^2(P_U\otimes P_\Gamma)$
as in Appendix~\ref{sa:proofep}.

\begin{theorem}[Joint limit at the two rates]\label{t:chaos}
Under the fixed-law conditions of Theorem~\ref{t:ep},
\[
 (\sqrt N\,\bar a,\sqrt T\,\bar d,W)
 \ \Rightarrow\
 \big(\mathbb U(a),\mathbb V(d),\mathcal I(v)+\G_e\big)
 \quad\text{in }\ell^\infty(\F)^3 ,
\]
where $\G_e$ is centered Gaussian with covariance $K_{e_1}$ and
independent of $(\mathbb U,\mathbb V)$. For any fixed pointwise
measurable $\B\subseteq\F$ with $a(f)=d(f)=0$ almost surely for
every $f\in\B$,
\[
 S|_{\B}\ \Rightarrow\ (\mathcal I(v)+\G_e)|_{\B}
 \quad\text{in }\ell^\infty(\B).
\]
\end{theorem}

Zero long-run variance of the time projection alone does not
justify the second limit. For example, if $d_t(f)=B_t-B_{t-1}$
for a bounded stationary sequence, then
$D(f)=\sqrt{N/T}(B_T-B_0)$ can contribute at rate $\scale$.

\begin{example}\label{ex:two}
Let $U_i$ be i.i.d.\ fair signs and $\Gamma_t$ an independent
stationary fair sign process with conditional mean $r\Gamma_{t-1}$
given its past, $|r|<1$. For $f_{it}=U_i\Gamma_t$, $g_{it}=\Gamma_t$
and $\omega^2=(1+r)/(1-r)$,
\[
 (\scale\,\bar f,\sqrt T\,\bar g)
 \Rightarrow (\omega Z_1 Z_2,\omega Z_2),
\]
where $Z_1,Z_2$ are independent standard normals. The two means
converge at different rates and share the same time shock $Z_2$.
\end{example}

\subsection{Wild bootstrap}

For each $f$, compute the centered unit and date means and the
double-demeaned observations,
\[
 \widehat a_i=\fb_{i\cdot}-\fb,\qquad
 \widehat d_t=\fb_{\cdot t}-\fb,\qquad
 \widehat w_{it}=f_{it}-\fb_{i\cdot}-\fb_{\cdot t}+\fb.
\]
To account for serial dependence in both common and idiosyncratic
shocks, we use blockwise constant time multipliers. Partition the
dates into consecutive blocks $I_1,\ldots,I_m$ of length
$b\asymp T^\zeta$, $0<\zeta<1/4$, allowing the last block to be
shorter. Draw mutually independent standard normal variables
$\xi_1,\ldots,\xi_N$ and $\gamma_1,\ldots,\gamma_m$,
independently of $(U,\Gamma,\eps)$, and set
\[
 \eta_t=\gamma_j \quad\text{for }t\in I_j.
\]
Thus, dates within the same block share a multiplier, whereas
multipliers across blocks are independent.
Use the same weights for every $f$ and compute
\begin{align}
 R^*(f)&=\sqrt{T/N}\sum_i\xi_i\widehat a_i(f),\qquad
 C^*(f)=\sqrt{N/T}\sum_t\eta_t\widehat d_t(f),\label{eq:rc}\\
 W^*(f)&=\frac{1}{\scale}\sum_{i,t}\xi_i\eta_t\widehat w_{it}(f).
 \label{eq:wild}
\end{align}
In Example~\ref{ex:two} the product draw satisfies
\[
 W^*(f)=\left\{N^{-1/2}\sum_i\xi_i(U_i-\bar U)\right\}
             C^*(g)/\sqrt N .
\]
Reusing the block weights reproduces the common factor in the limit.

Write $\mathcal L^*$ and $\pstar$ for law and probability conditional
on the data. Let $d_{\rm BL}$ denote bounded Lipschitz distance
for the supremum norm, using the maximum norm on products. Test
functions are bounded by one with Lipschitz constant at most one.
When a process is not Borel measurable, we interpret the comparison
using outer expectations of the test functions and outer probability
for the supremum over tests.

\begin{theorem}[Joint bootstrap approximation]\label{t:prod}
Let $b\asymp T^\zeta$ with $0<\zeta<1/4$. Under
Assumptions~\ref{a:sample} and~\ref{a:vc}, uniformly over the
admissible laws,
\begin{equation}\label{eq:prod}
 d_{\rm BL}\!\left\{
 \mathcal L^*\!\left(\frac{R^*}{\sqrt T},\frac{C^*}{\sqrt N},W^*\right),
 \mathcal L\!\left(\sqrt N\bar a,\sqrt T\bar d,W\right)
 \right\}=\op(1).
\end{equation}
\end{theorem}

Theorem~\ref{t:prod} justifies $(R^*+C^*)/\sqrt T$ for
\eqref{eq:fclt} and $W^*$ for $S$ on a fixed pointwise measurable
subclass of degenerate functions. It does not generally justify
combining the three draws for $S$. For instance, if $A,D,W$ are
all of order one, the first two target coordinates in
\eqref{eq:prod} converge to zero. Multiplication by $\sqrt T$ and
$\sqrt N$ to recover $A$ and $D$ magnifies the approximation error.

\subsection{Conditions for uniform inference}\label{sec:scale}

Write
\begin{equation}\label{eq:identity}
 R=A+W,\qquad C=D+W,\qquad S=R+C-W.
\end{equation}
Equivalently, $R=S-\E(S\mid\Gamma)$ and $C=S-\E(S\mid U)$,
where $\Gamma=(\Gamma_t)_{t\le T}$ and $U=(U_i)_{i\le N}$.

To compare laws with different projection sizes, define
\begin{equation}\label{eq:popscale}
 s=1+\sqrt T\sup_{f\in\F}\|a(f)\|_2+
       \sqrt N\sup_{f\in\F}\|d(f)\|_2 .
\end{equation}
Under complete degeneracy $s=1$. A fixed nonzero unit projection
gives $s\asymp\sqrt n$.

\begin{assumption}[Relative projection sizes]\label{a:relative}
The classes $\{\sqrt T\,a(f)/s:f\in\F\}$ and
$\{\sqrt N\,d(f)/s:f\in\F\}$ are uniformly bounded and of VC type
with common constants.
\end{assumption}

Assumption~\ref{a:relative} holds when both projections vanish or
$s\gtrsim\sqrt n$. For shrinking projections it limits concentration
on rare events. It holds, for example, if each projection lies in
a fixed finite-dimensional span of bounded functions with a uniformly
nonsingular second moment matrix.

Let $\mathcal P_{NT}$ be the class of laws satisfying
Assumptions~\ref{a:sample}-\ref{a:relative} with common bounds.
For fixed $\delta>0$, define
\begin{equation}\label{eq:nd}
 \mathcal P_{\mathrm{ND},NT}(\delta)
 =\left\{P\in\mathcal P_{NT}:
   \sup_{f\in\F}\{TK_a(f,f)+NK_d(f,f)\}\ge\delta n\right\}.
\end{equation}
Nondegeneracy requires substantial first-order variance for at least
one function. In Example~\ref{ex:two}, $g$ supplies that variance
even though $f$ is degenerate.

\section{Uniformly exact inference in Gaussian regimes}\label{sec:gauss}

We seek a common half-width $h$ such that $\fb\pm h$ covers $Pf$
simultaneously for all $f\in\F$. Coverage is the probability that
$\nk S\le\scale h$. If $S$ admits a Gaussian approximation,
we can obtain the critical value by estimating its covariance kernel
$K$ and simulating a centered Gaussian process.

\subsection{Covariance estimation}

The unit and time components $R$ and $C$ in \eqref{eq:identity}
each contain the residual $W$. Orthogonality gives
\[
 Q:=\cov(R)+\cov(C)=K+K_W,\qquad K_W=\cov(W).
\]
Thus adding the two covariances counts the residual twice.
To remove the extra copy, let $\widehat K_X$ denote the conditional
covariance kernel of $X^*$ in \eqref{eq:rc}-\eqref{eq:wild} for
$X=R,C,W$, and set
\begin{equation}\label{eq:kernel}
 \widehat Q=\widehat K_R+\widehat K_C,\qquad
 \widehat K_0=\widehat Q-\widehat K_W .
\end{equation}
The kernels are inner products of multiplier coefficients.
For instance, if $w_{ij}^b(f)=\sum_{t\in I_j}\widehat w_{it}(f)$
for date block $I_j$, then
$\widehat K_W(f,g)=(NT)^{-1}\sum_{i,j}w_{ij}^b(f)w_{ij}^b(g)$.

\begin{example}\label{ex:weak}
Let $N=T=n$ and $f_{it}=(\eps_{it}+U_i/\sqrt n)/2$ with independent
fair signs. The variance of $n\fb$ is $1/2$. The unit, time and
residual variance estimates converge to $1/2$, $1/4$ and $1/4$.
Thus \eqref{eq:kernel} gives $1/2+1/4-1/4=1/2$ in the limit.
Without the unit effect, all three estimates converge to $1/4$
and the correction again recovers the variance.
\end{example}

The correction can fail when the variance across units depends on
the realized common shocks. For the product in Example~\ref{ex:two},
the unit variance estimate converges in distribution to
$\omega^2 Z_2^2$. We next characterize when $\widehat K_0$ consistently estimates
$K$ on the scale $s^2$.

For a centered variable $X$, let $\kappa_4(X)=\E X^4-3(\E X^2)^2$.
Write $G_K$ for a centered Gaussian process with kernel $K$,
$\|M\|_{\max}=\sup_{f,g\in\F}|M(f,g)|$ and
\[
 \Delta_{NT}=\sup_{f,g\in\F}
  \big|\kappa_4\big((S(f)-S(g))/s\big)\big|.
\]

\begin{theorem}[Gaussian approximation]\label{t:character}
Along any sequence $P=P_{NT}\in\mathcal P_{NT}$, the following
conditions are equivalent.
\begin{enumerate}
\item $d_{\rm BL}\{\mathcal L(S/s),\mathcal L(G_K/s)\}\to0$.
\item $\|\widehat K_0-K\|_{\max}/s^2\to_p0$.
\item $\Delta_{NT}\to0$.
\end{enumerate}
\end{theorem}

A nonvanishing fourth cumulant of a scaled increment rules out
both Gaussian approximation and consistency of $\widehat K_0/s^2$.
When both projections vanish, the criterion reduces to a
restriction on how units share shocks. For $h=f-g$ let
$v_h=v_f-v_g$ and $V_h(u)=T^{-1/2}\sum_t v_h(u,\Gamma_t)$.
By Appendix~\ref{sa:diffuse}, condition~(iii) is then equivalent to
\[
 \sup_{h\in\F-\F}\E\Big[\big\{\E_\Gamma[V_h(U_1)V_h(U_2)]\big\}^2\Big]\to0 ,
\]
where $\E_\Gamma$ integrates over the common path. The inner expectation is the covariance of the two interaction
sums conditional on $U_1,U_2$. It must vanish in mean square,
uniformly in $h$, even though each sum can have positive limiting
variance.

\begin{example}[Group shocks]\label{ex:group}
Let $U_i=(J_i,A_i)$, where $J_i$ is uniform on $\{1,\ldots,m\}$
and $A_i$ is an independent fair sign. Start $\Gamma_t$ in its
stationary law of $m$ independent fair signs. At each date retain
the preceding vector with probability
$r\in[0,1)$ or refresh all signs independently. The refresh
decisions are independent across dates.
For $0\le x\le1$ take
\[
 f_{x,it}=A_i\Gamma_{t,J_i}\1\{J_i/m\le x\}.
\]
Both projections vanish. Interaction sums for different groups
have zero covariance, so the preceding supremum is $\omega_T^4/m$, where
$\omega_T^2=\V(T^{-1/2}\sum_t\Gamma_{t,1})$. As $m\to\infty$,
\[
 \{\scale\,\bar f_x:0\le x\le1\}
 \Rightarrow \{\sqrt{(1+r)/(1-r)}\,B(x):0\le x\le1\}
\]
for standard Brownian motion $B$. With fixed $m$, the fourth
cumulant of $\scale\,\bar f_1$ has a positive limit.
Appendix~\ref{sa:diffuse} gives the derivation.
\end{example}

\subsection{The Gaussian confidence band}

In finite samples $\widehat K_0$ can assign a negative variance to
a linear combination of functions. We use the population bounds
\begin{equation}\label{eq:order}
 Q/2\preceq K\preceq Q ,
\end{equation}
where $\preceq$ denotes positive semidefinite order on every finite
set of functions. These bounds follow from $Q=K+K_W$ and
$0\preceq K_W\preceq K$. Choose a measurable minimizer
\begin{equation}\label{eq:fit}
 \widehat K\in\arg\min_{\widehat Q/2\preceq M\preceq\widehat Q}
                   \|M-\widehat K_0\|_{\max}.
\end{equation}
For a single score this gives
$\max\{\widehat K_0,\widehat Q/2\}$. The upper bound controls
increments of the simulated Gaussian process.

The nonlinear projection falls outside the class of nonnegative
quadratic estimators studied by \citet[Sections 4.4-4.6]{McC}.
For a related projection see \citet{DZ}. Appendix~\ref{sa:fit}
gives a finite-dimensional representation of \eqref{eq:fit}.

Draw a centered Gaussian process $\widehat G$ with kernel
$\widehat K$. For any simulated process $X$, let $q_p^*(X)$ be
the conditional lower $p$-quantile of $\nk X$ given the data.
The Gaussian band has half-width
\begin{equation}\label{eq:gband}
 h_G=q_{1-\alpha}^*(\widehat G)/\scale .
\end{equation}

Let $\mathcal G_{NT}\subseteq\mathcal P_{NT}$ be a nonempty family
satisfying, for some fixed $v_0>0$,
\begin{equation}\label{eq:gclass}
 \sup_{P\in\mathcal G_{NT}}\Delta_{NT}\to0,\qquad
 \inf_{P\in\mathcal G_{NT}}\sup_{f\in\F}K(f,f)/s^2\ge v_0 .
\end{equation}

\begin{theorem}[Gaussian band]\label{t:gb}
Fix $0<\alpha<1$. Under \eqref{eq:gclass}, uniformly over
$\mathcal G_{NT}$,
\[
 \|\widehat K-K\|_{\max}/s^2=\op(1),\qquad
 d_{\rm BL}\{\mathcal L^*(\widehat G/s),\mathcal L(S/s)\}=\op(1).
\]
Moreover, $h_G=\Op(s/\scale)$ uniformly over $\mathcal G_{NT}$ and
\[
 \sup_{P\in\mathcal G_{NT}}
 \left|\PP_P\{\sup_{f\in\F}|\fb-Pf|\le h_G\}-(1-\alpha)\right|
 \longrightarrow0 .
\]
\end{theorem}

The variance bound in \eqref{eq:gclass} allows individual
coordinates to be constant. The nondegenerate class in \eqref{eq:nd}
satisfies both conditions in \eqref{eq:gclass} for all sufficiently
large $n$ whenever it is nonempty. More generally, the cumulant
condition follows if
$\sup_f|\sum_{i,t}v_f(U_i,\Gamma_t)|=\op(s\scale)$ uniformly,
as in Example~\ref{ex:weak}. Computing $h_G$ requires neither $s$
nor fourth moments.

For a fixed number $d$ of scores $f_1,\ldots,f_d$, write the
kernels as $d\times d$ matrices on these scores. Let
$\psi(x)=\min\{1,\max\{1/2,x\}\}$ and define
\[
 \widehat K_{\rm c}=\widehat Q^{1/2}
 \psi\!\left(\widehat Q^{-1/2}\widehat K_0\widehat Q^{-1/2}\right)
 \widehat Q^{1/2}.
\]
Here $\psi$ acts on the eigenvalues and $\widehat Q^{-1/2}$ is
zero on the null space of $\widehat Q$.

\begin{corollary}[Eigenvalue clipping]\label{c:clip}
Let $\F=\{0,f_1,\ldots,f_d\}$ or
$\F=\{u'f:\|u\|_2\le1\}$, where $f=(f_1,\ldots,f_d)'$ and
$d$ is fixed. Suppose \eqref{eq:gclass} holds and either
\[
 \liminf_{n\to\infty}\inf_{P\in\mathcal G_{NT}}
 \lambda_{\min}(Q/s^2)>0
 \quad\text{or}\quad
 \sup_{P\in\mathcal G_{NT}}\|K_W\|_{\max}/s^2\to0 .
\]
Then all conclusions of Theorem~\ref{t:gb} hold with
$\widehat K_{\rm c}$ in place of $\widehat K$, using
$\widehat K_{\rm c}(u'f,v'f)=u'\widehat K_{\rm c}v$ for contrasts.
\end{corollary}

Clipping avoids the optimization in \eqref{eq:fit}. The second
condition permits singular $Q$ when the residual covariance is
negligible relative to $s^2$.

\section{Uniform coverage over the full model}\label{sec:band}

The second band allows non-Gaussian interactions. To determine
whether to use the linear bootstrap, compute
\begin{equation}\label{eq:scale}
 \hin=1+\sqrt{T}\sup_{f\in\F}
   \left(\frac1N\sum_i\widehat a_i(f)^2\right)^{1/2}
 +\sqrt{N}\sup_{f\in\F}
   \left(\frac1T\sum_t\widehat d_t(f)^2\right)^{1/2}.
\end{equation}
Let $\lt=\log(en)$ and fix $\kappa,c>0$. The critical value $q$
is common to all $f\in\F$.

If $\hin>\kappa\lt^2$, add the unit and time draws in \eqref{eq:rc}
for each $f$ and record the largest absolute sum in each replication.
The critical value is
\begin{equation}\label{eq:linear}
 q=q_{1-\alpha}^*(R^*+C^*).
\end{equation}
If $\hin\le\kappa\lt^2$, also compute the residual draw in
\eqref{eq:wild}. Record the largest absolute value of each process
separately. Adding the three quantiles gives
\begin{equation}\label{eq:upper}
 q=q_{1-\alpha/3}^*(R^*)+q_{1-\alpha/3}^*(C^*)+
   q_{1-\alpha/3}^*(W^*).
\end{equation}

In either case, report $\fb\pm h$ for every $f\in\F$, where
\begin{equation}\label{eq:band}
 h=\frac{q+c\hin/\lt}{\scale}.
\end{equation}
The adjustment $c\hin/\lt$ allows for approximation error when
the distribution of a supremum has a point mass. By
Lemma~\ref{l:pilot}, $c\hin/\lt=\op(s)$ uniformly.

\begin{theorem}[Uniform coverage]\label{t:ordinary}
Fix $0<\alpha<1$ and $\kappa,c>0$. For $h$ in \eqref{eq:band}, let
$\phi_{NT}=\1\{\nk S>\scale h\}$.
\begin{enumerate}
\item Uniformly over $\mathcal P_{NT}$, $h=\Op(s/\scale)$, and
\(
 \limsup_{n\to\infty}\sup_{P\in\mathcal P_{NT}}
       \PP_P(\phi_{NT}=1)\le\alpha .
\)
\item For each fixed $\delta>0$ with
$\mathcal P_{\mathrm{ND},NT}(\delta)\ne\varnothing$,
\(
 \sup_{P\in\mathcal P_{\mathrm{ND},NT}(\delta)}
 \left|\PP_P(\phi_{NT}=1)-\alpha\right|\longrightarrow0 .
\)
Uniformly over this class,
$\scale h=q_{1-\alpha}^*(R^*+C^*)+\op(s)$.
\end{enumerate}
\end{theorem}

Part~(i) guarantees at least nominal asymptotic coverage even
when both projections vanish. Part~(ii) gives asymptotically exact
coverage under nondegeneracy. In that case the probability of
selecting \eqref{eq:linear} tends to one uniformly.

In every sample, \eqref{eq:upper} is at least as large as
\eqref{eq:linear}. If $s\ge\kappa\lt^2/2$, the adjusted linear
critical value bounds the noncoverage probability by
$\alpha+o(1)$. If $s<\kappa\lt^2/2$, the rule selects
\eqref{eq:upper} with probability tending to one. The proof then
bounds $R$ conditional on the common path, $C$ conditional on the
unit effects, and $W$ unconditionally.

Proposition~\ref{p:failure} in Appendix~\ref{sa:ordinary} illustrates
the risk of calibrating a test to the degenerate law. A local change
in the distribution of the unit effect leaves the mean at zero but
increases the quantiles of the absolute error, causing overrejection.

Let $m=m_{NT}\in\ell^\infty(\F)$ be deterministic. To test
$H_0:Pf=m(f)$ for every $f\in\F$, define
\[
 T_m=\sup_{f\in\F}|\fb-m(f)|,\qquad
 \|P-m\|_\F=\sup_{f\in\F}|Pf-m(f)|.
\]
Reject $H_0$ if $T_m>h$.

\begin{corollary}[Rejection probabilities]\label{c:power}
Let $h$ be as in Theorem~\ref{t:ordinary}.
\begin{enumerate}
\item Along every sequence, $P=P_{NT}\in\mathcal P_{NT}$, if 
\(
 \frac{\scale\,\|P-m\|_\F}{s}\longrightarrow\infty\), then \(\quad
 \PP_P(T_m>h)\longrightarrow1.
\)
\item Under the fixed-law conditions of Theorem~\ref{t:ep}, suppose
$P\in\mathcal P_{\mathrm{ND},NT}(\delta)$ eventually for some
$\delta>0$. Let $G=\G_a+\sqrt\lambda\,\G_d$ and let $q_G$ be
the $1-\alpha$ quantile of $\nk G$. If
$\|\sqrt N(P-m)-\Delta\|_\F\to0$ for some $\Delta\in\ell^\infty(\F)$
and $\PP\{\nk{G+\Delta}=q_G\}=0$, then
\[
 \PP_P(T_m>h)\longrightarrow\PP\{\nk{G+\Delta}>q_G\}.
\]
\end{enumerate}
\end{corollary}

Under complete degeneracy $s=1$, so part~(i) gives consistency
whenever $\scale\,\|P-m\|_\F\to\infty$. In the local power
calculation in part~(ii), the sampling law is fixed and the
target $m_{NT}$ approaches the mean function at rate $N^{-1/2}$.

\Needspace{12\baselineskip}
\section{Tests of stochastic dominance}\label{sec:sd}

Let $X_{it}$ and $Y_{it}$ be paired outcomes, with larger values
preferred. Assume bounded support and rescale both outcomes to
$[0,1]$ by the same fixed increasing affine transformation. For
$x\in[0,1]$, define
\[
\begin{aligned}
 f_{1,x}(X,Y)&=\1\{Y\le x\}-\1\{X\le x\},&
 \mu_1(x)&=F_Y(x)-F_X(x),\\
 f_{2,x}(X,Y)&=(x-Y)_+-(x-X)_+,&
 \mu_2(x)&=\int_0^x\mu_1(u)\,du .
\end{aligned}
\]
For $j\in\{1,2\}$, $\mu_j(x)=Pf_{j,x}$. Following
\citet*{BD} and \citet*{LMW}, we write the null that $Y$ weakly
dominates $X$ at order $j$ as
\begin{equation}\label{eq:sd}
 H_{0j}:\quad \mu_j(x)\le0\quad\text{for every }x\in[0,1].
\end{equation}

Let $\widehat\mu_j(x)=(NT)^{-1}\sum_{i,t}f_{j,x}(X_{it},Y_{it})$.
For $\F_j=\{f_{j,x}:x\in[0,1]\}\cup\{0\}$, write $s_j$ for
the scale in \eqref{eq:popscale} evaluated on $\F_j$.
Let $h_j$ denote the half-width on $\F_j$ and $\mathcal A_{j,NT}$
the corresponding class of laws, so that
\[
 (h_j,\mathcal A_{j,NT})=
 \begin{cases}
 (h_G,\mathcal G_{NT}) & \text{for the Gaussian band in \eqref{eq:gband}},\\
 (h,\mathcal P_{NT}) & \text{for the band in \eqref{eq:band}}.
 \end{cases}
\]
The sets of true and reported violations are
\[
 \mathcal V_j(P)=\{x\in[0,1]:\mu_j(x)>0\},\qquad
 \widehat{\mathcal V}_j=\{x\in[0,1]:\widehat\mu_j(x)>h_j\}.
\]
The rejection rule is
\begin{equation}\label{eq:sdtest}
 \text{reject }H_{0j}
 \quad\Longleftrightarrow\quad
 \widehat{\mathcal V}_j\ne\varnothing
 \quad\Longleftrightarrow\quad
 \sup_{x\in[0,1]}\widehat\mu_j(x)>h_j .
\end{equation}

\Needspace{10\baselineskip}
\begin{theorem}[Stochastic dominance]\label{t:sd}
Fix $j\in\{1,2\}$ and $0<\alpha<1$. Suppose
Assumptions~\ref{a:sample} and~\ref{a:relative} hold for $\F_j$.
For each of the two bands,
\begin{align*}
 \limsup_{n\to\infty}\sup_{P\in\mathcal A_{j,NT}}
  \PP_P\{\widehat{\mathcal V}_j\nsubseteq\mathcal V_j(P)\}
  &\le\alpha ,\\
 \limsup_{n\to\infty}
 \sup_{\substack{P\in\mathcal A_{j,NT}\\ \mathcal V_j(P)=\varnothing}}
  \PP_P\{\widehat{\mathcal V}_j\ne\varnothing\}
  &\le\alpha .
\end{align*}
Along every sequence $P=P_{NT}\in\mathcal A_{j,NT}$,
\[
 \frac{\scale}{s_j}\sup_{x\in[0,1]}\mu_j(x)\longrightarrow\infty
 \quad\Longrightarrow\quad
 \PP_P\{\widehat{\mathcal V}_j\ne\varnothing\}\longrightarrow1 .
\]
\end{theorem}

The first bound controls the probability of falsely reporting
a violation at any threshold, even when dominance fails at other
thresholds. Under $H_{0j}$ every reported violation is false,
so the second bound gives uniform size control. A one-sided test based on a two-sided band can be conservative
even when the band has asymptotically exact coverage. For
consistency it suffices that the largest violation dominate
$s_j/\scale$.

These guarantees apply separately to each order. To control false
reports across both orders, use one band on $\F_1\cup\F_2$ with
the assumptions imposed on the union.

For computation, use the distinct observed outcomes and the two
endpoints. Between consecutive grid points $\widehat\mu_1$ is
constant and $\widehat\mu_2$ is linear. Appendix~\ref{sa:sd}
shows that the statistic and both critical values can be
computed on this grid without discretization error.

\section{Simulations}\label{sec:mc}

We compare the Gaussian band in \eqref{eq:gband}, the band in
\eqref{eq:band} (Guarded) and the linear bootstrap (Linear).
Linear uses \eqref{eq:linear} in every sample without the
adjustment in \eqref{eq:band}. We set $N=T=n$, $\alpha=0.05$,
$b=\lfloor3n^{1/5}\rfloor$, $\kappa=0.15$ and $c=0.1$.
Each design uses 3,000 panels and 999 draws per panel. We estimate
the $p$-quantile by the order statistic of rank $\lceil999p\rceil$.
At 95\% coverage the Monte Carlo standard error is 0.40 percentage points.

\subsection{Simultaneous inference for linear contrasts}

We take the observation domain to be the Euclidean unit ball in
$\R^2$. The supremum over unit-ball contrasts is the Euclidean
norm of the error in the vector mean. The two suprema in
\eqref{eq:scale} use the largest singular values of the centered
unit and date mean matrices. Gaussian uses Corollary~\ref{c:clip},
including in designs outside its validity class.

For each coordinate, generate independent fair unit signs $U_i$,
a stationary common sign process $\Gamma_t$ and independent
stationary unit-specific sign processes $\eps_{it}$. At each date
the common process retains its previous value with probability
$0.35$ and otherwise draws a fresh fair sign. The corresponding
probability for each unit-specific process is $0.25$. Sources and
coordinates are independent. The table gives four times each
outcome, with $u=U_i$, $g=\Gamma_t$ and $e=\eps_{it}$.
\begin{center}
\begin{singlespace}
\begin{tabular}{@{}lll@{}}
\toprule
Design & First coordinate & Second coordinate\\
\midrule
Additive  & $u+g+e/2$ & $u+g+e/2$\\
Mixed     & $u+g+e/2$ & $ug$\\
Cell      & $e$ & $e$\\
Weak additive & $(u+g)/\sqrt n+e$ & $(u+g)/\sqrt n+e$\\
Product   & $ug$ & $ug$\\
Local both & $ug+2(u+g)/\sqrt n+e/2$ & $ug+2(u+g)/\sqrt n+e/2$\\
\bottomrule
\end{tabular}
\end{singlespace}
\end{center}

All means are zero. Additive and Mixed are nondegenerate, although
the second coordinate in Mixed is degenerate. At rate $n$, Cell and
Weak additive have Gaussian limits, while Product and Local both
retain a non-Gaussian interaction.

\begin{table}[!ht]
\centering
\caption{Simultaneous coverage and half-width for all linear contrasts}\label{tab:vec}
\begin{singlespace}\small
\renewcommand{\arraystretch}{1.14}
\begin{tabular*}{\linewidth}{@{}l@{\extracolsep{\fill}}r*{6}{r}@{}}
\toprule
&&\multicolumn{3}{c}{Coverage (\%)}&\multicolumn{3}{c}{Median of $n$ times half-width}\\
\cmidrule(lr){3-5}\cmidrule(lr){6-8}
Design & $n$ & Linear & Gaussian & Guarded & Linear & Gaussian & Guarded\\
\midrule
Additive & 64 & 92.33 & 92.13 & 92.73 & 7.94 & 7.92 & 8.04 \\
 & 144 & 93.43 & 93.27 & 93.73 & 12.24 & 12.21 & 12.36 \\
 & 400 & 93.27 & 93.10 & 93.60 & 20.65 & 20.65 & 20.81 \\
\addlinespace[2pt]
Mixed & 64 & 91.87 & 91.77 & 92.33 & 6.30 & 6.29 & 6.40 \\
 & 144 & 92.87 & 92.90 & 93.17 & 9.75 & 9.72 & 9.87 \\
 & 400 & 93.30 & 93.30 & 93.53 & 16.46 & 16.48 & 16.62 \\
\addlinespace[2pt]
Cell & 64 & 99.33 & 94.63 & 100.00 & 1.06 & 0.81 & 2.72 \\
 & 144 & 99.67 & 95.40 & 100.00 & 1.08 & 0.81 & 2.74 \\
 & 400 & 99.60 & 94.80 & 100.00 & 1.09 & 0.80 & 2.74 \\
\addlinespace[2pt]
Weak additive & 64 & 96.93 & 92.87 & 100.00 & 1.44 & 1.26 & 3.37 \\
 & 144 & 97.17 & 93.30 & 100.00 & 1.48 & 1.28 & 3.42 \\
 & 400 & 97.23 & 93.30 & 100.00 & 1.50 & 1.30 & 3.42 \\
\addlinespace[2pt]
Product & 64 & 99.80 & 99.70 & 100.00 & 1.14 & 0.91 & 3.11 \\
 & 144 & 99.83 & 99.73 & 100.00 & 1.13 & 0.88 & 3.18 \\
 & 400 & 99.97 & 99.93 & 100.00 & 1.16 & 0.90 & 3.25 \\
\addlinespace[2pt]
Local both & 64 & 95.33 & 92.70 & 100.00 & 2.33 & 2.18 & 5.25 \\
 & 144 & 95.60 & 92.67 & 100.00 & 2.40 & 2.24 & 5.40 \\
 & 400 & 96.13 & 93.60 & 100.00 & 2.42 & 2.26 & 5.44 \\
\bottomrule
\end{tabular*}
\par\smallskip
\begin{minipage}{\linewidth}\footnotesize
\emph{Notes.} The nominal probability of covering all contrasts
simultaneously is 95\%.
\end{minipage}
\end{singlespace}
\end{table}

In Additive and Mixed, Guarded selects the linear rule in every
replication. Coverage of all three bands falls short of 95\% even
at $n=400$ (Table~\ref{tab:vec}). The block estimator omits positive
autocovariances of the common shock across block boundaries.

In the other four designs, Guarded selects the separate bounds
and covers in all 3,000 replications. In Cell at $n=400$, the covariance correction reduces
the median scaled half-width from 1.09 to 0.80 and brings coverage
from 99.60\% to 94.80\%. Guarded has a median scaled half-width
of 2.74. Outside the Gaussian class, Gaussian coverage is 99.93\%
in Product and 93.60\% in Local both at this sample size.

\begin{table}[!ht]
\centering
\caption{Rejection frequencies under shifts of the first mean, $n=400$ (\%)}\label{tab:power}
\begin{singlespace}\small
\renewcommand{\arraystretch}{1.12}
\begin{tabular*}{\linewidth}{@{}ll@{\extracolsep{\fill}}rrrrr@{}}
\toprule
Design & Method & $\delta=0.5$ & $1$ & $2$ & $3$ & $4$\\
\midrule
Cell & Linear & 5.80 & 45.90 & 99.80 & 100.00 & 100.00 \\
 & Gaussian & 27.37 & 79.63 & 100.00 & 100.00 & 100.00 \\
 & Guarded & 0.00 & 0.00 & 1.40 & 79.40 & 100.00 \\
\addlinespace[2pt]
Weak additive & Linear & 6.93 & 24.70 & 85.80 & 99.80 & 100.00 \\
 & Gaussian & 14.23 & 38.97 & 92.53 & 99.93 & 100.00 \\
 & Guarded & 0.00 & 0.00 & 0.90 & 25.03 & 86.63 \\
\addlinespace[2pt]
Product & Linear & 3.93 & 45.50 & 92.13 & 98.70 & 99.83 \\
 & Gaussian & 21.23 & 64.30 & 94.33 & 99.00 & 99.90 \\
 & Guarded & 0.00 & 0.00 & 1.53 & 39.20 & 82.63 \\
\addlinespace[2pt]
Local both & Linear & 2.93 & 5.37 & 36.30 & 82.93 & 97.93 \\
 & Gaussian & 4.90 & 8.57 & 46.20 & 87.60 & 98.67 \\
 & Guarded & 0.00 & 0.00 & 0.00 & 0.03 & 2.33 \\
\bottomrule
\end{tabular*}
\par\smallskip
\begin{minipage}{\linewidth}\footnotesize
\emph{Notes.} The mean vector is $(\delta/n,0)'$. Each test uses
the zero vector as the null. Frequencies are unadjusted for size.
See Table~\ref{tab:vec} for coverage under the null.
\end{minipage}
\end{singlespace}
\end{table}

The shift of $\delta/n$ in the first mean leaves all centered
observations unchanged. In Cell at $\delta=1$, Gaussian rejects
in 79.63\% of the samples, Linear in 45.90\% and Guarded in none
(Table~\ref{tab:power}). In Local both, Guarded rejects in only
2.33\% of the samples even at $\delta=4$.

\subsection{First- and second-order dominance}

We observe a pair of outcomes on $\{0,1/2,1\}$ in each cell of a
$144$ by $144$ panel. An independent fair draw $J_{it}\in\{0,1\}$
selects the pair $\{J_{it}/2,(J_{it}+1)/2\}$. A positive sign assigns
the smaller outcome to $Y$ and a negative sign assigns it to $X$.
The baseline sign is $e$ in Cell and $ug$ in Product, with the same
dependence as in the first experiment. With the baseline sign the
marginal distributions agree.

In Crossing we independently select each cell with probability $4/n$
and set its sign to $2J_{it}-1$ if selected. The first-order differences
at $0$ and $1/2$ are then $(-2,2)/n$. The second-order differences at
$1/2$ and $1$ are $(-1,0)/n$. First-order dominance fails, while
second-order dominance holds. In Violation and Large we set the selected
signs to one, using probabilities $4/n$ and $16/n$, respectively.
Both first-order differences are $2/n$ in Violation and $8/n$ in Large.
Both dominance nulls are false in these two scenarios. For Gaussian we apply Corollary~\ref{c:clip}
to the two potentially nonzero coordinates, $0$ and $1/2$ for
first order and $1/2$ and $1$ for second order.

\begin{table}[!ht]
\centering
\caption{Rejection frequencies for the two dominance nulls (\%)}\label{tab:ranking}
\begin{singlespace}\small
\begin{tabular*}{\linewidth}{@{}ll@{\extracolsep{\fill}}rrrr@{}}
\toprule
&&\multicolumn{2}{c}{First order}&\multicolumn{2}{c}{Second order}\\
\cmidrule(lr){3-4}\cmidrule(lr){5-6}
Design & Scenario & Gaussian & Guarded & Gaussian & Guarded\\
\midrule
Cell & Equal & 2.43 & 0.00 & 2.43 & 0.00 \\
 & Crossing & 55.27 & 0.00 & 3.13 & 0.00 \\
 & Violation & 75.87 & 0.00 & 85.77 & 0.00 \\
 & Large & 100.00 & 99.80 & 100.00 & 100.00 \\
\addlinespace[3pt]
Product & Equal & 0.83 & 0.00 & 0.33 & 0.00 \\
 & Crossing & 60.73 & 0.00 & 0.07 & 0.00 \\
 & Violation & 77.17 & 0.00 & 81.03 & 0.00 \\
 & Large & 99.93 & 92.07 & 99.97 & 97.53 \\
\bottomrule
\end{tabular*}
\par\smallskip
\begin{minipage}{\linewidth}\footnotesize
\emph{Notes.} The null is that $Y$ dominates $X$ at the indicated
order. The test in \eqref{eq:sdtest} uses a separate two-sided 95\%
band for each order. Equal satisfies both nulls. Crossing satisfies
only the second-order null. Product lies outside the Gaussian class.
\end{minipage}
\end{singlespace}
\end{table}

In Cell under Crossing, Gaussian rejects first-order dominance
in 55.27\% of panels and second-order dominance in 3.13\%
(Table~\ref{tab:ranking}). In Violation, Guarded rejects neither
null in any replication. In Large, its rejection frequency exceeds
92\% for both orders and both designs.

\section{Conclusion}\label{sec:end}

When both projections vanish, Gaussian approximation depends on
how much common variation remains after conditioning on the unit
effects. In Example~\ref{ex:group}, two sampled units share a group
shock with probability $1/m$. As $m$ grows, the conditional
covariance of their interaction sums vanishes in mean square,
even though interactions account for all sampling variation.

The dominance tests illustrate the cost of allowing non-Gaussian
interactions. The separate bounds protect against false reports
across thresholds but can have little power against small violations.
Where the Gaussian approximation is valid, correcting for the
residual covariance can substantially narrow the band.

\bibliographystyle{chicago}
\bibliography{references}

\clearpage
\appendix
\numberwithin{equation}{section}
\numberwithin{table}{section}
\renewcommand{\theHsection}{app.\Alph{section}}
\renewcommand{\theHequation}{app.\Alph{section}.\arabic{equation}}
\renewcommand{\theHtable}{app.\Alph{section}.\arabic{table}}
\renewcommand{\theHlemma}{app.\Alph{section}.\arabic{lemma}}
\setstretch{1.48}
\tight
\pdfbookmark[1]{Supplementary Appendix}{supplement}
\begin{center}
\begin{spacing}{1.12}
{\large Supplementary Appendix to\par}
\vspace{6pt}
{\Large\bfseries \ourtitle\par}
\ifdefined\blindreview\else
\vspace{15pt}
{\large Ulrich Hounyo\qquad Jiahao Lin\qquad Xiaojun Song\par}
\vspace{10pt}
December 29, 2026
\fi
\end{spacing}
\end{center}

\allowdisplaybreaks[3]
\section{Bounds for the empirical processes}\label{sa:bounds}

Let $\|Y\|_p=(\E|Y|^p)^{1/p}$, $\|h\|_{Q,2}=(Qh^2)^{1/2}$ and
\[
 \omega_\delta(X)=\sup_{\rho(f,g)\le\delta}|X(f)-X(g)|.
\]
We use separable versions or outer expectations. All bounds are
uniform in the array. Constants may depend on the common bounds in
the assumptions, the bounds on $N/T$ and the indicated moment order.
A polynomial rate means $O(n^{-c_0})$ for some $c_0>0$.

\subsection{Entropy and moments}

Let $K$ be a probability kernel, $Kf(x)=\int f(y)K(x,dy)$
and $QK(B)=\int K(x,B)Q(dx)$. Jensen's inequality gives
\begin{align*}
 \|Kf-Kg\|_{Q,2}^2 &\le (QK)[(f-g)^2],\\
 N(\delta,K\F,L^2(Q))&\le N(\delta,\F,L^2(QK)).
\end{align*}
This includes composition with a measurable map by taking
$K(x,\cdot)$ to be a point mass. For $|f_j|,|g_j|\le M$,
\[
 \|f_1f_2-g_1g_2\|_{Q,2}
 \le M\sum_{j=1}^2\|f_j-g_j\|_{Q,2}.
\]
The corresponding bound for sums and differences holds with $M=1$.
For distances $d_1,\ldots,d_r$ on the same index set $H$,
\[
 N\big(\delta,H,\textstyle\sum_{j=1}^rd_j\big)
 \le\prod_{j=1}^r N\big(\delta/(2r),H,d_j\big)
\]
by choosing one index from each nonempty intersection of covering
balls. Taking the conditional expectations in \eqref{eq:projs} by
integration over the independent latent arguments therefore gives
\begin{equation}\label{eq:abcover}
 \sup_Q N(\delta,\{h_f:f\in\F\},L^2(Q))\le (C/\delta)^{v_1},
 \qquad \|h_f-h_g\|_2\le C\rho(f,g)
\end{equation}
for $h_f=a(f),d(f),w(f),v_f,e(f)$, $0<\delta\le1$. The
covering bound also holds for their squared differences.

For deterministic coefficient arrays $c(f)$, take independent
Rademacher signs $(\sigma_i)_i,(\tau_j)_j$ and put
$Z_f=\sum_{i,j}\sigma_i\tau_j c_{ij}(f)$.
Write $d_{ij}=c_{ij}(f)-c_{ij}(g)$. For $p\ge2$,
two applications of Khintchine's inequality yield
\begin{align*}
 \|Z_f-Z_g\|_p
 &\le C\sqrt p\left\|\sum_i
         \Big(\sum_j\tau_j d_{ij}\Big)^2\right\|_{p/2}^{1/2}\\
 &\le C\sqrt p\left(\sum_i\Big\|\sum_j\tau_jd_{ij}\Big\|_p^2\right)^{1/2}
 \le Cp\left(\sum_{i,j}d_{ij}^2\right)^{1/2}.
\end{align*}
The bound also applies to $Z_f=\sum_i\sigma_i c_i(f)$.
Let $\mathcal C=\{c(f)\}$ contain zero and suppose
$\sup_{c\in\mathcal C}|c|_2\le D\le L$ and
$N(u,\mathcal C,|\cdot|_2)\le (L/u)^v$ for $0<u\le D$,
where $|\cdot|_2$ denotes Euclidean norm. Then
\begin{equation}\label{eq:sign}
 \Big\|\sup_f|Z_f|\Big\|_p
 \le C_v D\{p+\log(eL/D)\}.
\end{equation}
The right side is zero for $D=0$. Otherwise use nets
$\mathcal C_j$ of radii $2^{-j}D$ with $\mathcal C_0=\{0\}$.
For $m$ variables,
$\|\max_{k\le m}|Y_k|\|_p\le e\max_k\|Y_k\|_{p+\log m}$.
At level $j$ there are at most $m_j=|\mathcal C_j||\mathcal C_{j-1}|$
links of length at most $3D2^{-j}$. Hence
\[
 \Big\|\sup_f|Z_f|\Big\|_p
 \le C D\sum_{j\ge1}2^{-j}(p+\log m_j)
 \le C_v D\sum_{j\ge1}2^{-j}\{p+j+\log(eL/D)\}.
\]
We use \eqref{eq:sign} conditionally on the coefficients, together
with symmetrization as in \citet[Chapters 2.2 and 2.3]{VW}.

\begin{lemma}\label{l:moment}
Let $(Y_t)$ be a centered sequence with $|Y_t|\le M$ almost surely
and $\beta_Y(k)\le C e^{-ck}$ for $k\ge1$. Put
$\sigma=\sup_t\|Y_t\|_2$. For each even $p\ge4$, if $(b_t)$ is
independent of $(Y_t)$ and $\sup_t\|b_t\|_p\le B_p$, then
\[
 \left\|m^{-1/2}\sum_{t=1}^m b_tY_t\right\|_p
 \le C_p\big(\sigma^{1/2}+m^{-1/4}\big).
\]
The same inequality holds for conditional norms and conditional
$\sigma$ if the centering, independence, mixing and moment conditions
hold under the conditional law almost surely with common bounds.
\end{lemma}

\begin{proof}
Let $\Pi_k$ be the partitions of $\{1,\ldots,k\}$, and for
$t_1\le\cdots\le t_k$ put $h=\max_{j<k}(t_{j+1}-t_j)$.
For $2\le k\le p$ the joint cumulant is
\[
 \kappa(Y_{t_1},\ldots,Y_{t_k})
 =\sum_{\pi\in\Pi_k}(-1)^{|\pi|-1}(|\pi|-1)!
     \prod_{B\in\pi}\E\prod_{r\in B}Y_{t_r}.
\]
Singleton blocks vanish. If $|Y_t|\le M$ and $|B|\ge2$, then
$|\E\prod_{r\in B}Y_{t_r}|\le M^{|B|-2}\sigma^2$.
For $h>0$, split at a largest gap and replace the right vector
by an independent copy. The resulting cumulant is zero. Each
moment crossing the split changes by at most $C_k\beta_Y(h)$.
Thus, including $h=0$,
\[
 |\kappa(Y_{t_1},\ldots,Y_{t_k})|
 \le C_k\min\{\sigma^2,e^{-ch}\}\le C_k\sigma e^{-ch/2}.
\]
The first date has at most $m$ choices, one gap equals $h$, and
the other $k-2$ gaps lie in $\{0,\ldots,h\}$. Summing gives
\[
 \sum_{t_1,\ldots,t_k=1}^m|\kappa(Y_{t_1},\ldots,Y_{t_k})|
 \le C_k m\sigma\sum_{h\ge0}(h+1)^{k-2}e^{-ch/2}
 \le C_k m\sigma .
\]
Let $\Pi_p^\circ$ exclude singleton blocks. By independence of the
weights from $Y$ and $\E|\prod_{j=1}^p b_{t_j}|\le C_p$,
\begin{align*}
 \E\left|m^{-1/2}\sum_tb_tY_t\right|^p
 &\le C_pm^{-p/2}\sum_{\pi\in\Pi_p^\circ}\prod_{B\in\pi}
  \sum_{(t_j)_{j\in B}}|\kappa((Y_{t_j})_{j\in B})|\\
 &\le C_pm^{-p/2}\sum_{j=1}^{p/2}(m\sigma)^j
 \le C_p(\sigma^{p/2}+m^{-p/2}).
\end{align*}
Taking $p$th roots proves the claim.
\end{proof}

\subsection{Stochastic equicontinuity at the two scales}

\begin{lemma}\label{l:mod}
Let $X$ be one of the two processes
\begin{equation}\label{eq:processes}
 X(g)=\frac{1}{\sqrt m}\sum_{j=1}^m b_j\{g(X_j)-\E g(X_j)\},
 \qquad
 X(f)=\frac{1}{\scale}\sum_{i,t}z_i b_t w_{it}(f).
\end{equation}
In the first case $m\asymp n$, the $X_j$ are i.i.d.\ or stationary
and geometrically absolutely regular, and the functions $g$ form a
pointwise measurable, uniformly bounded VC-type class. In the second
case Assumptions~\ref{a:sample}--\ref{a:vc} hold.
The two weight families are independent. Jointly, the weights are
independent of $(X_j)_j$ in the first case and of all latent
variables $(U,\Gamma,\eps)$ in the second. The $z_i$ are all one
or independent standard normals. The $b_j$ are all one,
independent standard normals, or independent standard normals
repeated on deterministic blocks. Use
$\rho(g,g')=\|g(X_1)-g'(X_1)\|_2$ in the first case and
$\rho(f,f')=\|f(Z_{11})-f'(Z_{11})\|_2$ in the second.
For every $1\le p<\infty$ and $a>0$, uniformly over these laws,
\begin{align}
 \|\sup |X|\|_p&\le C_p,\qquad
 \lim_{\delta\downarrow0}\limsup_n\|\omega_\delta(X)\|_p=0,\label{eq:mod1}\\
 \|\omega_{n^{-a}}(X)\|_p&=O(n^{-c_{p,a}})
       \quad\text{for some }c_{p,a}>0.\label{eq:mod2}
\end{align}
\end{lemma}

\begin{proof}
We may adjoin zero and work on countable determining subclasses.
Indeed, for pointwise approximants $f_j\to f$, $g_j\to g$,
bounded convergence gives $X(f_j)\to X(f)$ and
$\rho(f_j,g_j)\to\rho(f,g)$. A modulus on the full class is thus
bounded by the countable modulus at twice the radius.

For even $q\ge4$ we first show
\begin{equation}\label{eq:increments}
 \|X(f)-X(g)\|_q\le C_q\{\rho(f,g)^{1/2}+n^{-1/4}\}.
\end{equation}
For the first process apply Lemma~\ref{l:moment} to the centered
difference. For the second, write $h=f-g$ and
\[
 Y_i=T^{-1/2}\sum_tb_tw_{it}(h),\quad
 \sigma^2(u)=\E[w_{it}(h)^2\mid U_i=u],\quad
 \mathcal H=\sigma(\Gamma_t,b_t:1\le t\le T).
\]
Given $U_i=u$, $w_{it}(h)$ is centered and its mixing coefficient
is at most $\beta_\Gamma+\beta_\eps$. By Lemma~\ref{l:moment}
and \eqref{eq:abcover},
\[
 \|Y_i\mid U_i=u\|_q\le C_q(\sigma(u)^{1/2}+T^{-1/4}),
 \qquad \int\sigma^2(u)\,dP_U(u)\le C\rho(f,g)^2.
\]
Since $U_i$ is independent of $\mathcal H$, Minkowski and
conditional Jensen give
\begin{align*}
 \|\E(Y_i^2\mid\mathcal H)\|_{q/2}
 &\le \int\|\E(Y_i^2\mid\mathcal H,U_i=u)\|_{q/2}\,dP_U(u)\\
 &\le \int\|Y_i\mid U_i=u\|_q^2\,dP_U(u)
 \le C_q\{\rho(f,g)+T^{-1/2}\}.
\end{align*}
Given $\mathcal H$, the $z_iY_i$ are independent and centered.
Conditional Rosenthal and $\|Y_i\|_q\le C_q$ yield
\[
 \Big\|N^{-1/2}\sum_i z_iY_i\Big\|_q
 \le C_q\big\{\|\E(Y_i^2\mid\mathcal H)\|_{q/2}^{1/2}
          +N^{-1/2+1/q}\|Y_i\|_q\big\},
\]
which proves \eqref{eq:increments}.

We treat $\rho(f,g)\le n^{-2}$ separately because of the additive
term in \eqref{eq:increments}. Set $l=\lceil C_q'\log(en)\rceil$.
Split the dates into consecutive blocks $I_j$ of length $l$, retaining
the shorter final block, and treat each parity of $j$ separately.
For $V_t=(\Gamma_t,\eps_{1t},\ldots,\eps_{Nt})$,
\[
 \beta_V(k)\le\beta_\Gamma(k)+N\beta_\eps(k).
\]
For either parity $J$, couple the blocks $(V_t)_{t\in I_j}$,
$j\in J$, to independent copies $\widetilde V_{I_j}$ with their
respective marginal laws. Sequential maximal coupling, as in
\citet[Lemma 4.1]{Yu}, gives
\[
 \PP(\exists j\in J:\widetilde V_{I_j}\ne V_{I_j})
 \le |J|\beta_V(l)\le C n^2 e^{-cl}.
\]
Use a coupling independent of $U$ and the weights.
The analogous one-series probability is at most $Cne^{-cl}$.
The $L^{2q}$ norm of the normalized absolute weight sum is at most
$C_q n$. By H\"older, the $L^q$ cost of a failure is at most
$C_q n(n^2 e^{-cl})^{1/(2q)}=O(n^{-2})$ for $C_q'$ sufficiently large.

On the independent blocks write $T_J=\sum_{j\in J}|I_j|\asymp T$,
$\widetilde Z_{it}=(U_i,\widetilde\Gamma_t,\widetilde\eps_{it})$,
and $P_J h=(NT_J)^{-1}\sum_i\sum_{j\in J}\sum_{t\in I_j}h(\widetilde Z_{it})$,
where the row sum is over all $1\le i\le N$. For a bounded VC-type
class $H$ of cell functions containing zero, put
\[
 H_i(h)=T_J^{-1}\sum_{j\in J}\sum_{t\in I_j}h(\widetilde Z_{it}),
 \qquad B_j(h)=\frac{1}{NT_J}\sum_{i=1}^N\sum_{t\in I_j}
          \E_U h(\widetilde Z_{it}).
\]
Here $\E_U$ integrates out the unit effects with the coupled blocks
fixed. We have
\[
 P_Jh-\E P_Jh
 =N^{-1}\sum_i\{H_i(h)-\E_UH_i(h)\}
    +\sum_{j\in J}\{B_j(h)-\E B_j(h)\}.
\]
The first sum has conditionally independent row terms and the second
has independent block terms. For $d=h-h'$,
\begin{align*}
 \sum_i|H_i(d)/N|^2 &\le N^{-1}P_Jd^2,\\
 \sum_{j\in J}|B_j(d)|^2 &\le(l/T_J)\E_U P_Jd^2 .
\end{align*}
In \eqref{eq:sign} the two coefficient radii and entropy constants
are therefore of orders $N^{-1/2}$ and $(l/T_J)^{1/2}$,
respectively. Symmetrization gives
\[
 \Big\|\sup_{h\in H}|P_Jh-\E P_Jh|\Big\|_q
 \le C_q(N^{-1/2}+\sqrt{l/T_J}).
\]
For a single series set $P_Jh=T_J^{-1}\sum_{j\in J}\sum_{t\in I_j}
h(\widetilde X_t)$. The block term alone gives $C_q\sqrt{l/m}$.
Take $H=\{(h_f-h_g)^2:\rho(f,g)\le n^{-2}\}$ for $h_f=v_f,e(f)$
or the centered one-series functions. By \eqref{eq:abcover},
$\sup_{h\in H}\E P_Jh\le C n^{-4}$. Consequently
\begin{equation}\label{eq:D}
 \Delta^2:=\sup_{h\in H}P_Jh,\qquad
 \|\Delta^2\|_q\le C_q(n^{-4}+\sqrt{l/n}).
\end{equation}

For $d=h_f-h_g$ with $\rho(f,g)\le n^{-2}$, the panel coefficients
for $j\in J$ are
\[
 c_{ij}(d)=\frac{z_i}{\scale}\sum_{t\in I_j} b_t d(\widetilde Z_{it}).
\]
Let $M=\max(1,\max_{i,t}|z_i b_t|)$, using $z_i=1$ for one series.
For any two differences $d,d'$,
\[
 \sum_i\sum_{j\in J}|c_{ij}(d)-c_{ij}(d')|^2
 \le \frac{lM^2}{NT}\sum_i\sum_{j\in J}\sum_{t\in I_j}
           (d-d')^2(\widetilde Z_{it})
 \le lM^2 P_J(d-d')^2.
\]
For $v$, $\E_U c_{ij}=0$ and $\E_{\widetilde\Gamma}c_{ij}=0$
with the weights fixed. Symmetrizing over rows given the blocks
and then over blocks given the rows gives
\[
 \Big\|\sup_d\big|\sum_{i,j}c_{ij}(d)\big|\Big\|_q
 \le 4\Big\|\sup_d\big|\sum_{i,j}\sigma_i\tau_j c_{ij}(d)\big|\Big\|_q .
\]
For $e$, conditional on the units, common blocks and weights,
the $c_{ij}$ are independent over $(i,j)$ and centered. A single
symmetrization gives the same inequality with constant two and
independent signs $\sigma_{ij}$. In the one-series case use
$c_j(d)=m^{-1/2}\sum_{t\in I_j}b_t d(\widetilde X_t)$ and
independent signs $\tau_j$.

In all cases \eqref{eq:sign} applies with $D=\sqrt l M\Delta$ and
$L=C\sqrt l M$. Since $\|M\|_{2q}\le C_q\log(en)$ and
$x\log(eC/x)\lesssim x^{1/2}$ for $0<x\le C$, combining the
two parities and the coupling error gives
\begin{align}
 \|\omega_{n^{-2}}(X)\|_q
 &\le C_q\{n^{-2}+\sqrt l\,\|M\|_{2q}\|\Delta^2\|_{q/2}^{1/4}\}
 \nonumber\\
 &\le C_q n^{-1/8}\log^{13/8}(en).\label{eq:abfine}
\end{align}

For $n^{-2}\le\delta\le1$, put $j_0=\lceil\log_2(1/\delta)\rceil$
and $J_n=\lceil2\log_2 n\rceil$. Choose population nets
$F_j$ of radius $2^{-j}$, cardinality at most $C2^{vj}$, and maps
$\pi_j f\in F_j$ with $\rho(f,\pi_j f)\le2^{-j}$.
Let $M_j$ be the largest increment between $F_j$ and $F_{j-1}$ at
distance at most $3\cdot2^{-j}$, using two copies of $F_{j_0}$ and
radius $4\cdot2^{-j_0}$ at $j=j_0$. Telescoping gives
\[
 \omega_\delta(X)\le
  2\omega_{n^{-2}}(X)+2\sum_{j=j_0}^{J_n}M_j .
\]
Each maximum uses at most $C2^{2vj}$ pairs. For even
$q>32(v+1)+p$, \eqref{eq:increments} and \eqref{eq:abfine} imply
\begin{align*}
 \|M_j\|_p&\le C_q2^{2vj/q}(2^{-j/2}+n^{-1/4}),\\
 \|\omega_\delta(X)\|_p
 &\le C_q\{\delta^{1/2-2v/q}+n^{-1/4+4v/q}
                     +n^{-1/8}\log^{13/8}(en)\}.
\end{align*}
For $0<a\le2$ take $\delta=n^{-a}$ in the last inequality.
For $a>2$ use $\omega_{n^{-a}}(X)\le\omega_{n^{-2}}(X)$.
A fixed finite net of
radius one gives $\sup|X|\le\max_{f\in F_0}|X(f)|+\omega_1(X)$.
Apply \eqref{eq:increments} against the zero function to complete
\eqref{eq:mod1}--\eqref{eq:mod2}.
\end{proof}

\section{Joint weak convergence}\label{sa:proofep}

\subsection{Proof of Theorem~\ref{t:ep}}

Apply Lemma~\ref{l:mod} with weights equal to one. By
\eqref{eq:abcover} and \eqref{eq:sum},
\begin{align*}
 \E\nk{\sqrt N\,\bar a}+\E\nk{\sqrt T\,\bar d}+\E\nk W&\le C,\\
 \E\nk{\fb-Pf-\bar a-\bar d}
  &=(NT)^{-1/2}\E\nk W\le C(NT)^{-1/2},\\
 \E\nk{\fb-Pf}&\le C\{N^{-1/2}+T^{-1/2}+(NT)^{-1/2}\}.
\end{align*}
The projection distances satisfy
$\|a(f)-a(g)\|_2\vee\|d(f)-d(g)\|_2\le\rho(f,g)$.
Thus \eqref{eq:mod1} gives equicontinuity in $\rho$ for all three
processes.

For fixed $f_1,\ldots,f_k$ and $u\in\R^k$, put
$Y_t=\sum_{j=1}^k u_jd_t(f_j)$, $\gamma_r=\cov(Y_0,Y_r)$ and
$\Omega=\sum_r\gamma_r$. Boundedness and mixing give
$|\gamma_r|\le C_u e^{-c|r|}$. For $I\subseteq\{1,\ldots,T\}$,
\[
 \V\Big(T^{-1/2}\sum_{t\in I}Y_t\Big)
 \le \frac{|I|}{T}\sum_r|\gamma_r|.
\]
Take $L=\lfloor T^{1/4}\rfloor$, $g=\lceil C'\log T\rceil$ and
$k_T=\lfloor T/(L+g)\rfloor$. Keep intervals
$I_j=\{(j-1)(L+g)+1,\ldots,(j-1)(L+g)+L\}$, $1\le j\le k_T$.
The omitted normalized sum has variance
$O(g/L+(L+g)/T)=o(1)$. The retained sums can be coupled to
independent copies $B_j$ of $T^{-1/2}\sum_{t\in I_j}Y_t$ at total
error $O(k_T e^{-cg})=o(1)$ for large $C'$. Moreover,
\[
 \max_j|B_j|\le C_u L/\sqrt T=o(1),\qquad
 \sum_j\V(B_j)=\frac{k_TL}{T}
    \sum_{|r|<L}(1-|r|/L)\gamma_r\longrightarrow\Omega .
\]
The Lindeberg theorem for $\Omega>0$ and Chebyshev's inequality
for $\Omega=0$ give $T^{-1/2}\sum_t Y_t\Rightarrow N(0,\Omega)$.
Together with the i.i.d.\ central limit theorem for $a_i$ and
independence of $U$ and $\Gamma$, this gives joint
finite-dimensional convergence. Total boundedness and
\eqref{eq:mod1} then give
$(\sqrt N\bar a,\sqrt T\bar d)\Rightarrow(\G_a,\G_d)$ in
$\ell^\infty(\F)^2$ by \citet[Section 1.5]{VW}. Hence
\[
 \sqrt N(\fb-Pf)
 =\sqrt N\bar a+\sqrt{N/T}\,\sqrt T\bar d+W/\sqrt T
 \Rightarrow\G_a+\sqrt\lambda\,\G_d .
\]
\hfill$\square$

\subsection{Proof of Theorem~\ref{t:chaos}}

For a bounded function $r$ centered in each argument, define
\[
 V_{NT}(r)=\frac1{\scale}\sum_{i,t}r(U_i,\Gamma_t),\qquad
 \gamma_k(r)=\E[r(U_1,\Gamma_0)r(U_1,\Gamma_k)].
\]
Terms in distinct rows have zero covariance conditional on $\Gamma$.
Conditioning instead on $U_1$ and using the mixing bound gives,
for $\|r\|_\infty\le M$,
\begin{align}
 \E V_{NT}(r)^2
 &=\sum_{|k|<T}(1-|k|/T)\gamma_k(r),\nonumber\\
 |\gamma_k(r)|&\le\min\{\|r\|_2^2,C_Me^{-c|k|}\},\nonumber\\
 \sum_k|\gamma_k(r)|&\le(2b+1)\|r\|_2^2+C_M e^{-cb},
 \qquad b\ge1.\label{eq:abvariance}
\end{align}
In particular, $\sup_{N,T}\E V_{NT}(r)^2\to0$ as
$\|r\|_2\to0$ for a fixed envelope.

Let $\mathcal U_m$ and $\mathcal T_m$ be increasing finite
partitions generating the two latent Borel fields modulo null sets.
For $B\in\mathcal U_m$ and $C\in\mathcal T_m$, let $c_{BC}$ be the
average of $v_f$ on $B\times C$ under $P_U\otimes P_\Gamma$,
setting the coefficient to zero on null cells. With
$p_B=\1_B-P_U(B)$, $q_C=\1_C-P_\Gamma(C)$, separate centering gives
\[
 v_{f,m}=\E[v_f\mid\mathcal U_m\otimes\mathcal T_m]
   =\sum_{B,C}c_{BC}p_Bq_C,\qquad
 \|v_{f,m}-v_f\|_2\to0,\quad
 \|v_{f,m}\|_\infty\le\|v_f\|_\infty .
\]
For any finite sum $r=\sum_jp_jq_j$ of centered factors, independence
of $\mathbb U$ and $\mathbb V$ gives
\begin{align*}
 \E\mathcal I(r)^2
 &=\sum_{j,l}\E[p_j(U_1)p_l(U_1)]
     \sum_{k\in\mathbb Z}\E[q_j(\Gamma_0)q_l(\Gamma_k)]\\
 &=\sum_{k\in\mathbb Z}\gamma_k(r).
\end{align*}
Thus two representations agreeing almost surely give the same
$\mathcal I(r)$ in $L^2$. By \eqref{eq:abvariance},
\[
 \lim_{m,l\to\infty}\E|\mathcal I(v_{f,m})-\mathcal I(v_{f,l})|^2=0,
 \qquad
 \lim_{m\to\infty}\sup_{N,T}\E|V_{NT}(v_{f,m}-v_f)|^2=0.
\]
The same bounds hold for uniformly bounded, separately centered
step approximations, so the mean-square limit is unique. At fixed $m$,
\[
 V_{NT}(v_{f,m})=
 \sum_{B,C}c_{BC}
 \Big(\frac1{\sqrt N}\sum_i p_B(U_i)\Big)
 \Big(\frac1{\sqrt T}\sum_t q_C(\Gamma_t)\Big)
 \Rightarrow\mathcal I(v_{f,m}).
\]
Apply the joint central limit theorem from the preceding proof to
the factors and the projections of a finite collection of functions.
Letting $m\to\infty$ yields
\[
 (\sqrt N\bar a,\sqrt T\bar d,V_{NT}(v))
 \ \xrightarrow{\mathrm{fidi}}\
 (\mathbb U(a),\mathbb V(d),\mathcal I(v)).
\]

For the remaining term fix $h=\sum_{j=1}^k u_j f_j$ and write
$e_{it}=e_{it}(h)$, $Y_i=T^{-1/2}\sum_t e_{it}$,
$\mathcal H=\sigma(U_1,\ldots,U_N,\Gamma_1,\ldots,\Gamma_T)$.
Given $\mathcal H$ the $Y_i$ are independent and centered.
The conditional mixing bound for $(e_{it})_t$ is
$\beta_\eps(r)$ even though the functions of $\eps_{it}$ vary
with $t$. The conditional version of Lemma~\ref{l:moment} yields
\[
 \max_{i\le N}\E(Y_i^4\mid\mathcal H)\le C_h,\qquad
 N^{-2}\sum_i\E(Y_i^4\mid\mathcal H)\le C_h/N.
\]
For $0\le r<T$, let
$\psi_r(U_i,\Gamma_t,\Gamma_{t+r})=\E(e_{it}e_{i,t+r}\mid\mathcal H)$
for $1\le t\le T-r$. Conditional centering and mixing give
$|\psi_r|\le C_h e^{-cr}$. Define
\[
 D_{r,NT}=\frac{1}{N(T-r)}\sum_{i=1}^N\sum_{t=1}^{T-r}
                 \psi_r(U_i,\Gamma_t,\Gamma_{t+r}).
\]
For each fixed $r$, independence over $U_i$ conditional on $\Gamma$
and the ergodic theorem give
\begin{align*}
 \E\big|D_{r,NT}-\E(D_{r,NT}\mid\Gamma)\big|^2&\le C_h/N,\\
 \E(D_{r,NT}\mid\Gamma)
 &=\frac1{T-r}\sum_{t=1}^{T-r}\int
    \psi_r(u,\Gamma_t,\Gamma_{t+r})\,dP_U(u)
 \to_p \E(e_{10}e_{1r}).
\end{align*}
The omitted tail at lags $r>b$ is bounded by $C_h e^{-cb}$,
uniformly in $N,T$. It follows that
\[
 V_e:=\frac1N\sum_i\E(Y_i^2\mid\mathcal H)
 =D_{0,NT}+2\sum_{r=1}^{T-1}(1-r/T)D_{r,NT}
 \to_p K_{e_1}(h,h).
\]
For $z\in\R$, write $\mathrm{i}=\sqrt{-1}$. The conditional third
absolute moments are uniformly bounded, so Taylor's formula gives
\begin{align*}
 \E\big[\exp(\mathrm{i}z N^{-1/2}\textstyle\sum_iY_i)\mid\mathcal H\big]
 &=\prod_i\left\{1-\frac{z^2}{2N}\E(Y_i^2\mid\mathcal H)
                    +O_{z,h}(N^{-3/2})\right\}\\
 &=\exp\{-z^2V_e/2+O_{z,h}(N^{-1/2})\}
 \to_p e^{-z^2 K_{e_1}(h,h)/2}.
\end{align*}
The convergence also holds in $L^1$ by boundedness, including
$K_{e_1}(h,h)=0$. For every $\mathcal H$-measurable $B_{NT}$ with
$|B_{NT}|\le1$,
\[
 \E\left[B_{NT}\exp\Big(\mathrm{i}z N^{-1/2}\sum_iY_i\Big)\right]
 -\E[B_{NT}]e^{-z^2 K_{e_1}(h,h)/2}\longrightarrow0.
\]
Taking $B_{NT}$ to be the characteristic-function integrand for
any linear combination of the projections and the interactions
establishes the asserted independence in the joint limit.

Finally $W(f)=V_{NT}(v_f)+(NT)^{-1/2}\sum_{i,t}e_{it}(f)$.
Joint finite-dimensional convergence and \eqref{eq:mod1} yield
the claimed process convergence. For a pointwise measurable
degenerate subclass $\B$ with countable determining set $\B_0$,
\[
 \PP\Big(\bigcap_{f\in\B_0}\bigcap_{i,t}
         \{a_i(f)=d_t(f)=0\}\Big)=1 .
\]
Bounded convergence in the conditional integral versions extends
the equalities to $\B$, so $S|_{\B}=W|_{\B}$ almost surely.
\hfill$\square$

\section{Conditional Gaussian comparisons}\label{sa:comparison}

Let $m\asymp n$, $p\le Cn^C$ and write $\E_{\mathcal A}$ for
expectation given a $\sigma$-field $\mathcal A$. Conditional on
$\mathcal A$, the vectors $X_1,\ldots,X_m\in\R^p$ are a stretch of
a centered stationary sequence. Assume that, for some $C,c>0$,
\[
 \beta_{X\mid\mathcal A}(k)\le Cn^C e^{-ck}\quad\text{a.s.},\qquad
 \E\|X_1\|_\infty^q\le C_q\quad (1\le q<\infty).
\]
The moment bound is unconditional. Let $I_j$ be consecutive blocks of
length $b\asymp m^\zeta$, $0<\zeta<1/4$, retaining the last block
if shorter. For conditionally i.i.d.\ vectors we also allow $b=1$. Set
$b_i=\gamma_j$ for $i\in I_j$, with independent standard normals
$\gamma_j$ independent of $(\mathcal A,X_1,\ldots,X_m)$. Define
\[
 G=m^{-1/2}\sum_i X_i,\qquad
 G^{*\circ}=m^{-1/2}\sum_i b_iX_i,\qquad
 G^*=G^{*\circ}-m^{-1/2}\sum_i b_i\bar X .
\]
Let $\E_b$ integrate the multipliers only. Write
$\Sigma=\cov(G\mid\mathcal A)$ and $\mathcal N_\Sigma h=\int h\,dN(0,\Sigma)$.

Fix $K>0$ and $\eta\asymp\lt^{-K}$.
Let $a$ be smooth and nondecreasing, with $a(u)=0$ for $u\le0$
and $a(u)=1$ for $u\ge1$. Put
\[
 L=\log(2p),\quad \theta=4L/\eta,\quad
 M_\theta(x)=\theta^{-1}\log\sum_j e^{\theta x_j},\qquad
 \psi_z(x)=a\!\left(\frac{M_\theta(x)-z-\eta/4}{\eta/2}\right).
\]

\begin{lemma}\label{l:compare}
Under the conditions above, for all $x\in\R^p$ and $z\in\R$,
\[
 \1\{\max_j x_j>z+\eta\}\le\psi_z(x)\le\1\{\max_j x_j>z\}.
\]
For each $H\in\{G^*,G^{*\circ}\}$ there exists $c_0>0$ such that
\begin{align}
 &\E\sup_z\big|\E_{\mathcal A}\psi_z(G)-\mathcal N_\Sigma\psi_z\big|
   +\E\sup_z\big|\E_b\psi_z(H)-\mathcal N_\Sigma\psi_z\big|
    =O(n^{-c_0}),\label{eq:cdnormal}\\
 &\E\sup_z\big|\E_{\mathcal A}\psi_z(G)-\E_b\psi_z(H)\big|
   =O(n^{-c_0}).\label{eq:smooth}
\end{align}
For fixed $p$, the left sides of \eqref{eq:cdnormal} and
\eqref{eq:smooth} are $o(1)$ with $\sup_z$ and $\psi_z$ replaced
by $\sup_{h\in{\rm BL}_1}$ and $h$, respectively. Both comparisons
hold under uniformly bounded $\mathcal A$-measurable rescaling of
each coordinate common to all $i$.
\end{lemma}

\begin{proof}
For $k=1,2,3$, define the derivative bound
\[
 D_k(h)=\sup_x\sum_{j_1,\ldots,j_k=1}^p
     |\partial_{j_1}\cdots\partial_{j_k}h(x)|.
\]
The indicator bounds follow from
$0\le M_\theta(x)-\max_j x_j\le\eta/4$. Since
$\pi_j=\partial_j M_\theta=e^{\theta x_j}/\sum_r e^{\theta x_r}$
satisfies $\partial_l\pi_j=\theta\pi_j(\1\{j=l\}-\pi_l)$,
\begin{align*}
 D_1(M_\theta)&=1,\quad D_2(M_\theta)\le2\theta,\quad
 D_3(M_\theta)\le6\theta^2,\\
 \sup_z D_k(\psi_z)&\le C_k\eta^{-k}L^{k-1},\qquad k=1,2,3.
\end{align*}
We prove the comparison uniformly for $|h|\le1$ with
$D_k(h)\le D_k$, where the $D_k$ grow at most as fixed powers of $\lt$.

Choose $\nu>0$ with $3\nu+2\zeta<1/2$ and $2\nu<\zeta/2$.
For the i.i.d.\ case with $b=1$ require only $3\nu<1/2$.
For $M=n^\nu$, let
$[x]_M$ truncate coordinates to $[-M,M]$ and put
$Y_i=[X_i]_M-\E_{\mathcal A}[X_i]_M$. For fixed $q,r\ge1$,
\[
 \big\|\|X_i-Y_i\|_\infty\big\|_q
 \le 2\big\|\|X_i\|_\infty\1\{\|X_i\|_\infty>M\}\big\|_q
 \le 2M^{-r/q}(\E\|X_i\|_\infty^{q+r})^{1/q}.
\]
Denote the sums based on $Y$ by a subscript $Y$ and set
$\Sigma_Y=\cov(G_Y\mid\mathcal A)$. By Minkowski and Cauchy--Schwarz,
for each fixed $D>0$, choosing $r$ large enough gives
\begin{align*}
 \max_{V=G,G^*,G^{*\circ}}\big\|\|V-V_Y\|_\infty\big\|_2
 &\lesssim \sqrt m\,\big\|\|X_1-Y_1\|_\infty\big\|_2=O(n^{-D}),\\
 \E\|\Sigma-\Sigma_Y\|_{\max}
 &\le \big\|\|G-G_Y\|_\infty\big\|_2
       \big\|\|G\|_\infty+\|G_Y\|_\infty\big\|_2=O(n^{-D}).
\end{align*}
Here the second factor is $O(\sqrt m)$ and the first bound holds
with arbitrarily large $D$.

For the dependent sequence put $l=\lceil C'\log n\rceil$,
$J=\lfloor m/(b+l)\rfloor$, and partition the first $J(b+l)$
indices into alternating stretches
\[
 B_j=\{(j-1)(b+l)+1,\ldots,(j-1)(b+l)+b\},\qquad
 F_j=\{(j-1)(b+l)+b+1,\ldots,j(b+l)\}.
\]
Writing $Y_I=\sum_{i\in I}Y_i$, we may couple the $Y_{B_j}$ to
conditionally independent copies $\widetilde Y_{B_j}$ and separately
couple the $Y_{F_j}$ to conditionally independent copies
$\widetilde Y_{F_j}$. The total failure probability given $\mathcal A$
is at most
\[
 CJn^C(e^{-cl}+e^{-cb})=O(n^{-D})
\]
for any prescribed $D$ by choice of $C'$. Indeed the expected
total variation distance from the marginal block law at each
successive coupling is bounded by the corresponding mixing coefficient.
Since $\|Y_{F_j}\|_\infty\le2Ml$, Hoeffding's inequality gives
\[
 \PP\left\{\left\|\sum_{j=1}^J\widetilde Y_{F_j}\right\|_\infty>x
       \,\middle|\,\mathcal A\right\}
 \le 2p\exp\{-x^2/(8JM^2 l^2)\}.
\]
Integrating and including the remaining $m-J(b+l)$ terms yields,
for $V_j=m^{-1/2}\widetilde Y_{B_j}$,
\begin{equation}\label{eq:cdgaps}
 \E_{\mathcal A}\left\|G_Y-\sum_j V_j\right\|_\infty
 \lesssim M\left(l\sqrt{L/b}+\frac{b+l}{\sqrt m}\right)
           +O(n^{-D}).
\end{equation}
Here and below the coupling exponent can be increased to absorb
polynomial factors. In the i.i.d.\ case with $b=1$ take $l=0$,
$J=m$ and $V_j=Y_j/\sqrt m$ with zero approximation error.

Let $Z_j$ be conditionally independent centered Gaussian vectors
independent of the $V_j$ given $\mathcal A$, with
$\E_{\mathcal A} Z_jZ_j'=\E_{\mathcal A}V_jV_j'$. Define
$T_j=\sum_{k<j} Z_k+\sum_{k>j}V_k$ and
$\Sigma_B=\sum_j \E_{\mathcal A}V_jV_j'$. The first two conditional
moments match. Taylor expansion at $T_j$ gives
\begin{align*}
 \left|\E_{\mathcal A} h\left(\sum_j V_j\right)-\mathcal N_{\Sigma_B}h\right|
 &\le\sum_j\left|\E_{\mathcal A}\{h(T_j+V_j)-h(T_j+Z_j)\}\right|\\
 &\le \tfrac16 D_3\sum_j\E_{\mathcal A}
           (\|V_j\|_\infty^3+\|Z_j\|_\infty^3)\\
 &\lesssim D_3 L^{3/2}\, M^3 b^2/\sqrt m .
\end{align*}
The last bound uses $\|V_j\|_\infty\le 2Mb/\sqrt m$ and the
Gaussian maximum bound with this same upper bound on the
coordinate standard deviations.

To compare the covariances, set
$\Lambda_k=\E_{\mathcal A}Y_1Y_{1+k}'$,
$\Lambda_{-k}=\Lambda_k'$ for $k\ge0$, and
$V(r)=\sum_{|k|<r}(1-|k|/r)\Lambda_k$. For $j=0,1$,
\[
 \|\Lambda_k\|_{\max}\lesssim M^2\min(1,Cn^Ce^{-c|k|}),
 \qquad
 \sum_{k\in\mathbb Z}(1+|k|)^j\|\Lambda_k\|_{\max}
 \lesssim M^2\lt^{j+1}.
\]
Consequently, with $V(\infty)=\sum_k\Lambda_k$,
\[
 \|V(r)-V(\infty)\|_{\max}
 \le r^{-1}\sum_k|k|\|\Lambda_k\|_{\max}
 \lesssim M^2\lt^2/r .
\]
The uncentered multiplier covariance is
$\widehat\Sigma^\circ=m^{-1}\sum_jY_{I_j}Y_{I_j}'$.
Counting pairs within each block gives
\begin{align*}
 \Sigma_Y&=V(m),\qquad \Sigma_B=(Jb/m)V(b),\\
 \E_{\mathcal A}\widehat\Sigma^\circ
 &=m^{-1}\sum_j |I_j|V(|I_j|).
\end{align*}
Since $1-Jb/m\le l/b+(b+l)/m$, the two discrepancies obey
\begin{align}
 &\|\Sigma_B-\Sigma_Y\|_{\max}
  +\|\E_{\mathcal A}\widehat\Sigma^\circ-\Sigma_Y\|_{\max}
 \lesssim M^2\left(\frac{\lt^2}{b}+\frac{b\lt}{m}\right).
 \label{eq:cdbias}
\end{align}
For the conditionally i.i.d.\ construction with $b=1$ the left side is zero.

For the fluctuation of $\widehat\Sigma^\circ$ take full odd and
even blocks separately. Within either group $\mathcal J$ the
coupling error is at most $Cmn^Ce^{-cb}$ in the dependent case
and zero under independence. Write $H_j=Y_{I_j}Y_{I_j}'/b$.
The bound $\|H_j\|_{\max}\le4bM^2$ and Hoeffding's inequality over
$p^2$ entries imply
\begin{align*}
 \E_{\mathcal A}\left\|\frac bm\sum_{j\in\mathcal J}
       (H_j-\E_{\mathcal A}H_j)\right\|_{\max}
 &\lesssim \frac bm bM^2\sqrt{|\mathcal J|L}+O(n^{-D}),\\
 \E_{\mathcal A}\|\widehat\Sigma^\circ-
                     \E_{\mathcal A}\widehat\Sigma^\circ\|_{\max}
 &\lesssim M^2\left(b\sqrt{bL/m}+b^2/m\right)+O(n^{-D}).
\end{align*}
The final term inside parentheses bounds the incomplete block.
Applying the same odd and even argument to sums over blocks of
length $\lceil C'\log n\rceil$ gives
$\E_{\mathcal A}\|\bar Y\|_\infty\lesssim M\lt/\sqrt m$.
For the covariance $\widehat\Sigma$ of the centered multiplier sum,
\[
 \|\widehat\Sigma-\widehat\Sigma^\circ\|_{\max}
 \le m^{-1}\sum_j |I_j|^2
       (4M\|\bar Y\|_\infty+\|\bar Y\|_\infty^2)
 \le 6 bM\|\bar Y\|_\infty .
\]

For positive semidefinite matrices $P,Q$, Gaussian interpolation
along $P_t=tP+(1-t)Q$ gives
\begin{align*}
 \mathcal N_P h-\mathcal N_Q h
 &=\tfrac12\int_0^1\sum_{j,k}(P-Q)_{jk}
               \mathcal N_{P_t}(\partial_{jk}h)\,dt,\\
 |\mathcal N_P h-\mathcal N_Q h|
 &\le\tfrac12 D_2\|P-Q\|_{\max}
\end{align*}
by Gaussian integration by parts \citep[Theorem~1]{CCK}.
Adding $\epsilon I$ to both matrices and letting $\epsilon\downarrow0$
covers singular laws. Conditional on the sample the two multiplier
laws for $Y$ are exactly Gaussian. Combining the interpolation
bound, \eqref{eq:cdgaps}, the Taylor bound and \eqref{eq:cdbias}
bounds the left side of \eqref{eq:cdnormal}, up to a power of
$\lt$, by
\[
 M\{b^{-1/2}+b/\sqrt m\}
 +M^3 b^2/\sqrt m
 +M^2\{b^{-1}+b^{3/2}/\sqrt m+b^2/m\}+O(n^{-D}).
\]
For $b=1$ omit the gap terms and $M^2/b$. All remaining exponents
are negative by the choice of $\nu$. This proves
\eqref{eq:cdnormal} and \eqref{eq:smooth}.

For fixed $p$ and $h$ in the unit bounded Lipschitz class use
$h_\epsilon(x)=\E h(x+\epsilon Z)$, $Z\sim N(0,I_p)$,
$\epsilon=\lt^{-1}$. Then
\[
 \|h_\epsilon-h\|_\infty\le\epsilon\E\|Z\|_\infty,\qquad
 D_k(h_\epsilon)\le C_p\epsilon^{-k}\quad(k=1,2,3).
\]
The same argument applies uniformly to these convolutions. Bounded
$\mathcal A$-measurable rescaling preserves both assumptions on $X_i$.
\end{proof}

When two samples and their multipliers are independent, the same
bounds apply to the sum of the separately normalized processes.
Indeed, with $P_r,Q_r$ the two pairs of probability laws and $*$
denoting convolution,
\[
 P_1*P_2-Q_1*Q_2=(P_1-Q_1)*P_2+Q_1*(P_2-Q_2).
\]
All translates $h(\cdot+y)$ have the same derivative bounds.

\section{The product bootstrap and conditional laws}\label{sa:prod}
\subsection{Passing from finite nets to score classes}\label{sa:net}

For a deterministic subclass $\B\subseteq\F$, use the sum $d$ of
the population $L^2$ distances for the component classes in the
comparison. For $W$ use $\rho$. When the scaled projections are
present add their $L^2$ distances as in \eqref{eq:metric}.
Appendix~\ref{sa:bounds} gives an internal net $\B_r$ with a map
$\pi_r:\B\to\B_r$ such that
\[
 |\B_r|\le Cr^{-C},\qquad
 \sup_{f\in\B}d(f,\pi_r f)\le r .
\]
If a process has a varying scalar coefficient $u(f)\in[0,1]$, add
$|u(f)-u(g)|$ to $d$ and use
\[
 |u(f)X(f)-u(g)X(g)|\le |X(f)-X(g)|+
              |u(f)-u(g)|\,\|X\|_\B .
\]
For $X_r=X\circ\pi_r$, Lemma~\ref{l:mod} and H\"older's inequality
give, for the finite sums below with bounded multiplier moments,
\begin{align}
 \E\|X-X_{n^{-2}}\|_\B&=O(n^{-c_0}),\qquad
 \lim_{r\downarrow0}\limsup_n\E\|X-X_r\|_\B=0.
 \label{eq:cdnet}
\end{align}
These bounds also hold with either sign or on the union of the
two signed classes. For a nonmeasurable supremum the bounds use
outer expectations of the full-class modulus.

Let $X,Y$ have respective laws under $P_1,P_2$ and write
$M_X=\sup_\B X$, $M_{X,r}=\max_{\B_r}X$, and similarly for $Y$.
Either probability may be conditional. Put $r=n^{-2}$,
$t=\lt^{-K}$ and use the smooth maximum of
Lemma~\ref{l:compare} with $\eta=t/2$. Write
\begin{align*}
 e_X&=P_1\{\|X-X_r\|_\B>t/4\},\qquad
 e_Y=P_2\{\|Y-Y_r\|_\B>t/4\},\\
 a_r&=\sup_z|P_1\psi_z(X|_{\B_r})-P_2\psi_z(Y|_{\B_r})|.
\end{align*}
By Markov's inequality, $\E(e_X+e_Y)\lesssim n^{-c_0}/t$.
For every $z$,
\begin{align*}
 P_1\{M_X>z+t\}
 &\le P_1\{M_{X,r}>z+3t/4\}+e_X\\
 &\le P_1\psi_{z+t/4}(X|_{\B_r})+e_X\\
 &\le P_2\{M_{Y,r}>z+t/4\}+a_r+e_X\\
 &\le P_2\{M_Y>z\}+a_r+e_X+e_Y .
\end{align*}
Thus whenever $\E a_r=o(1)$ we obtain, uniformly in $z$,
\begin{equation}\label{eq:tail}
 P_1\{M_X>z+\lt^{-K}\}\le P_2\{M_Y>z\}+\op(1)
\end{equation}
and the reverse comparison by exchanging the pairs. The error is
$o(1)$ in $L^1$. No continuity of the supremum distribution is needed.

\subsection{Proof of Theorem~\ref{t:prod}}

For multipliers $z_i,b_t$ write
\[
 W^{z,b}(U,\Gamma,\eps)
   =(NT)^{-1/2}\sum_{i,t}z_i b_t w_{it},\qquad W^{1,1}=W .
\]
Here $U=(U_i)_{i\le N}$, $\Gamma=(\Gamma_t)_{t\le T}$ and
$\eps=(\eps_{it})_{i,t}$. Primes denote independent copies of
entire collections. For latent quantities, $\estar$ and $\pstar$
hold $(U,\Gamma,\eps)$ fixed and integrate only the multipliers.
For observable statistics these coincide with conditioning on the data.

We first prove the extra comparison needed in Appendix~\ref{sa:ordinary}.
For any deterministic $\B\subseteq\F$ containing zero and $K>0$,
\begin{equation}\label{eq:prodprob}
 \sup_{z\in\R}\left[\PP\{\sup_\B W>z+\lt^{-K}\}
          -\pstar\{\sup_\B W^*>z\}\right]_+=\op(1).
\end{equation}
The same result holds in the reverse direction and with both signs
reversed. In the next two comparisons restrict the processes to
$\B_{n^{-2}}$ and choose smoothing width $\lt^{-K}/2$ in Lemma~\ref{l:compare}.

First consider the date vectors
\[
 X_t(f)=N^{-1/2}\sum_i \xi_i w_{it}(f),\qquad
 T^{-1/2}\sum_t\eta_t X_t=W^{\xi,\eta}(U,\Gamma,\eps).
\]
Given $(U,\xi)$ these vectors are stationary, and
\begin{align*}
 \E[X_t(f)\mid U,\xi]
   &=N^{-1/2}\sum_i\xi_i\E[w_{it}(f)\mid U_i]=0,\\
 \beta_{X\mid U,\xi}(k)
   &\le\beta_\Gamma(k)+\sum_{i=1}^N\beta_{\eps_i}(k)
    \le C(N+1)e^{-ck}.
\end{align*}
The mixing bound follows by coupling the $N+1$ independent paths
separately. To verify the moment bound, condition instead on
$\Gamma_t$. The rows are then i.i.d., with
$\E[w_{it}(f)\mid\Gamma_t]=0$. The conditional class of row functions
has the common VC bounds of Appendix~\ref{sa:bounds}, hence
\[
 \E[\nk{X_t}^q\mid\Gamma_t]\le C_q
\]
by the one-series part of Lemma~\ref{l:mod}. The uncentered
comparison in Lemma~\ref{l:compare} now gives
\begin{align}
 &\E\sup_z\left|\E_\eta\psi_z(W^{\xi,\eta}(U,\Gamma,\eps))
       -\E_{\Gamma',\eps'}\psi_z(W^{\xi,1}(U,\Gamma',\eps'))\right|
       =O(n^{-c_0}).\label{eq:cddate}
\end{align}
The outer expectation includes $\xi$.

For the unit comparison define
\[
 Y_i(f)=T^{-1/2}\sum_t w_{it}(f;U_i,\Gamma'_t,\eps'_{it}),\qquad
 N^{-1/2}\sum_i\xi_iY_i=W^{\xi,1}(U,\Gamma',\eps').
\]
Given $\Gamma'$ the vectors $Y_i$ are i.i.d. and centered. Conditional
on $U_i$, the series in the definition of $Y_i$ is centered and has
mixing bound $\beta_\Gamma(k)+\beta_\eps(k)$. Hence
$\E[\nk{Y_i}^q\mid U_i]\le C_q$ by Lemma~\ref{l:mod}.
Applying the independent comparison of Lemma~\ref{l:compare} gives
\begin{align}
 &\E\sup_z\left|\E_\xi\psi_z(W^{\xi,1}(U,\Gamma',\eps'))
       -\E_{U',\eps''}\psi_z(W^{1,1}(U',\Gamma',\eps''))\right|
       =O(n^{-c_0}).\label{eq:cdunit}
\end{align}
Thus the first replacement draws $(\Gamma',\eps')$ jointly across
dates. The second draws $(U',\eps'')$ jointly across rows.
In particular, with
$B_z(U)=\E_{\xi,\Gamma',\eps'}\psi_z(W^{\xi,1}(U,\Gamma',\eps'))$,
Jensen's inequality gives
\begin{align*}
 \E\sup_z|\estar\psi_z(W^{\xi,\eta})-\E\psi_z(W)|
 &\le\E\sup_z|\estar\psi_z(W^{\xi,\eta})-B_z(U)|\\
 &\quad+\E\sup_z|B_z(U)-\E\psi_z(W)|
 =O(n^{-c_0}).
\end{align*}

Demeaning both dimensions is equivalent to centering both weights.
Indeed, as the two projections drop out,
\begin{align}
 W^*&=(NT)^{-1/2}\sum_{i,t}(\xi_i-\bar\xi)(\eta_t-\bar\eta)w_{it}
 \notag\\
 &=W^{\xi,\eta}-\bar\eta W^{\xi,1}
               -\bar\xi W^{1,\eta}+\bar\xi\bar\eta W.
 \label{eq:cdcenter}
\end{align}
The multiplier averages satisfy
$\E\bar\xi^2=1/N$ and
$\E\bar\eta^2=T^{-2}\sum_j|I_j|^2\le b/T$.
By Lemma~\ref{l:mod} and Cauchy--Schwarz,
\begin{align*}
 \E\nk{W^*-W^{\xi,\eta}}
 &\lesssim \sqrt{b/T}+N^{-1/2}+\sqrt{b/(NT)},\\
 \E\sup_z|\estar\psi_z(W^*)-\estar\psi_z(W^{\xi,\eta})|
 &\lesssim \lt^K(\sqrt{b/T}+N^{-1/2})=o(1).
\end{align*}
The second line concerns the same finite net. Applying
\eqref{eq:tail} proves \eqref{eq:prodprob} in both directions.

For the joint law, take a fixed-radius $\rho$-net of $\F$ and define
\[
 A^z(U)=N^{-1/2}\sum_i z_i a_i,\qquad
 D^b(\Gamma)=T^{-1/2}\sum_t b_t d_t .
\]
In this proof $A^1=\sqrt N\,\bar a$ and $D^1=\sqrt T\,\bar d$.
On the net put
\begin{align*}
 V_0&=(A^\xi(U),D^\eta(\Gamma),W^{\xi,\eta}(U,\Gamma,\eps)),\\
 V_1&=(A^\xi(U),D^1(\Gamma'),W^{\xi,1}(U,\Gamma',\eps')),\\
 V_2&=(A^1(U'),D^1(\Gamma'),W^{1,1}(U',\Gamma',\eps'')).
\end{align*}
Use the fixed-dimensional version of Lemma~\ref{l:compare} twice.
In \eqref{eq:cddate} apply it to $(d_t,X_t)$ holding $A^\xi(U)$
fixed. In \eqref{eq:cdunit} apply it to $(a_i,Y_i)$ holding
$D^1(\Gamma')$ fixed. Fixing one argument preserves the bounded
Lipschitz bounds on the others, so
\begin{align*}
 \E\sup_{h\in{\rm BL}_1}|\estar h(V_0)-\E h(V_2)|
 &\le\E\sup_{h\in{\rm BL}_1}\left|
       \E_\eta h(V_0)-\E_{\Gamma',\eps'}h(V_1)\right|\\
 &\quad+\E\sup_{h\in{\rm BL}_1}\left|
       \E_\xi h(V_1)-\E_{U',\eps''}h(V_2)\right|=o(1).
\end{align*}
In the second line Jensen's inequality integrates the intermediate
sample $(\Gamma',\eps')$. Direct expansion gives
\begin{align*}
 R^*/\sqrt T-A^\xi
 &=T^{-1/2}(W^{\xi,1}-\bar\xi W)-\bar\xi A^1,\\
 C^*/\sqrt N-D^\eta
 &=N^{-1/2}(W^{1,\eta}-\bar\eta W)-\bar\eta D^1.
\end{align*}
Thus the sum of their expected supremum norms is
$O(N^{-1/2}+\sqrt{b/T})$. Together with \eqref{eq:cdcenter} this
transfers the finite-net assertion to the feasible draws.

Let $V^*=(R^*/\sqrt T,C^*/\sqrt N,W^*)$ and
$V=(\sqrt N\,\bar a,\sqrt T\,\bar d,W)$. Extend each net vector
by $f\mapsto\pi_r f$ and use the maximum of the three supremum norms,
denoted by $\|\cdot\|$. The extension has operator norm one, so
\begin{align*}
 \E d_{\rm BL}\{\mathcal L^*(V^*),\mathcal L(V)\}
 &\le \E\|V^*-V^*_r\|+\E\|V-V_r\|\\
 &\quad+\E d_{\rm BL}\{\mathcal L^*(V^*_r),\mathcal L(V_r)\}.
\end{align*}
For each fixed $r$ the last term is $o(1)$. By \eqref{eq:cdnet}
the first two terms vanish as $n\to\infty$ followed by $r\downarrow0$.
The same errors bound the upper and lower expectation gaps because
the finite-net maps are measurable. Markov's inequality proves
\eqref{eq:prod}.\hfill$\square$

\subsection{Linear and conditional approximations}

Define the multiplier sum formed from the latent projections by
\[
 L^\circ(f)=\sqrt{T/N}\sum_i\xi_i\{a_i(f)-\bar a(f)\}
        +\sqrt{N/T}\sum_t\eta_t\{d_t(f)-\bar d(f)\}.
\]
\begin{lemma}\label{l:three}
Suppose Assumptions~\ref{a:sample}--\ref{a:relative} hold.
For each fixed $K>0$ and deterministic $\B\subseteq\F$ containing
zero, \eqref{eq:tail} holds in both directions for each row of
\[
\begin{array}{ccl}
 X & Y & (P_1,P_2)\\[2pt]\hline
 (A+D)/s & L^\circ/s & (\PP,\pstar)\\
 R/s & R^*/s & (\PP(\cdot\mid\Gamma),\pstar)\\
 C/s & C^*/s & (\PP(\cdot\mid U),\pstar).
\end{array}
\]
For each pair $\E(\nk X+\nk Y)\lesssim1$, with expectations
over the sample and the multipliers. Moreover,
\begin{equation}\label{eq:diff}
 \E\nk{R^*+C^*-L^\circ}+\E\nk{S-A-D}\lesssim1 .
\end{equation}
\end{lemma}

\begin{proof}
For vectors $x_1,\ldots,x_m$ and weights $b_j$ write
\[
 H_m(x)=m^{-1/2}\sum_j x_j,\qquad
 H_m^b(x)=m^{-1/2}\sum_j b_j(x_j-\bar x).
\]
Use the four lists
\begin{align*}
 u_i&=\sqrt T\,a_i/s,\qquad r_i=u_i+s^{-1}T^{-1/2}\sum_t w_{it},\\
 v_t&=\sqrt N\,d_t/s,\qquad c_t=v_t+s^{-1}N^{-1/2}\sum_i w_{it}.
\end{align*}
By \eqref{eq:projs} and \eqref{eq:identity},
\begin{align*}
 ((A+D)/s,L^\circ/s)
 &=\big(H_N(u)+H_T(v),H_N^\xi(u)+H_T^\eta(v)\big),\\
 (R/s,R^*/s)&=(H_N(r),H_N^\xi(r)),\\
 (C/s,C^*/s)&=(H_T(c),H_T^\eta(c)).
\end{align*}
For instance $r_i-\bar r=\sqrt T\,\widehat a_i/s$ and
$c_t-\bar c=\sqrt N\,\widehat d_t/s$.

The $u_i$ and $v_t$ are independent lists of bounded functions
by Assumption~\ref{a:relative}. Use the independent-sum comparison
in Appendix~\ref{sa:comparison}. For the last two rows the
conditioning and moment bounds are
\begin{align*}
 &\E[r_i\mid\Gamma]=0,\qquad (r_i)_{i\le N}
                   \text{ i.i.d.\ given }\Gamma,\\
 &\E[c_t\mid U]=0,\qquad
   \beta_{c\mid U}(k)\le C(N+1)e^{-ck},\\
 &\E\nk{r_i}^q+\E\nk{c_t}^q
 \lesssim_q 1+
 \E\left\|T^{-1/2}\sum_t w_{it}\right\|_\F^q+
 \E\left\|N^{-1/2}\sum_i w_{it}\right\|_\F^q
 \lesssim_q1 .
\end{align*}
The last inequality applies Lemma~\ref{l:mod} first given $U_i$
and then given $\Gamma_t$. Lemma~\ref{l:compare} applies on each
net of Appendix~\ref{sa:net}. To extend the comparison, use
\begin{align*}
 H_N^\xi(r)&=H_N^\xi(u)+s^{-1}(W^{\xi,1}-\bar\xi W),\\
 H_T^\eta(c)&=H_T^\eta(v)+s^{-1}(W^{1,\eta}-\bar\eta W).
\end{align*}
The modulus and moment bounds in Lemma~\ref{l:mod} apply to every
term by H\"older's inequality, $s\ge1$ and the normal moment bounds
on $\bar\xi,\bar\eta$. This proves \eqref{eq:tail} and the six
moment bounds. Adding these identities and using $S-A-D=W$ gives
\[
 R^*+C^*-L^\circ=W^{\xi,1}+W^{1,\eta}-(\bar\xi+\bar\eta)W ,
\]
which proves \eqref{eq:diff}.
\end{proof}

\begin{lemma}\label{l:pilot}
Uniformly over $\mathcal P_{NT}$,
\[
 \frac{|\hin-s|}{1+s n^{-1/4}}=\Op(1),\qquad
 \frac{\hin}{s}+\frac{s}{\hin}=\Op(1).
\]
\end{lemma}

\begin{proof}
For any list $x$ define
$D_m(x)=\sup_f\{m^{-1}\sum_j(x_j(f)-\bar x(f))^2\}^{1/2}$.
With $u,v,r,c$ as in the preceding proof, \eqref{eq:scale} becomes
\[
 \hin=1+sD_N(r)+sD_T(c).
\]
Since demeaning is an orthogonal projection,
\begin{align*}
 s^2|D_N(r)-D_N(u)|^2
 &\le N^{-1}\sum_i\left\|T^{-1/2}\sum_t w_{it}\right\|_\F^2,\\
 s^2|D_T(c)-D_T(v)|^2
 &\le T^{-1}\sum_t\left\|N^{-1/2}\sum_i w_{it}\right\|_\F^2.
\end{align*}
Both right sides have bounded expectations. Thus
$\hin=1+s\{D_N(u)+D_T(v)\}+\Op(1)$.

For $(x,m)=(u,N),(v,T)$ put
$\sigma_x=\sup_f\{\E x_1(f)^2\}^{1/2}$. The scaled projection
classes and their squares have bounded envelopes and polynomial
covering numbers. Lemma~\ref{l:mod} yields
\begin{align*}
 |D_m(x)^2-\sigma_x^2|
 &\le\sup_f\left|m^{-1}\sum_j\{x_j(f)^2-\E x_j(f)^2\}\right|
       +\sup_f|\bar x(f)|^2\\
 &=\Op(m^{-1/2})+\Op(m^{-1}),\\
 |D_m(x)-\sigma_x|&\le |D_m(x)^2-\sigma_x^2|^{1/2}
   =\Op(m^{-1/4}).
\end{align*}
By \eqref{eq:popscale}, $1+s(\sigma_u+\sigma_v)=s$, proving the
first assertion. For each $\epsilon>0$ choose $M$ so that
$|\hin-s|\le M(1+sn^{-1/4})$ with probability at least $1-\epsilon$
uniformly for large $n$. On this event, when $Mn^{-1/4}\le1/2$,
\[
 \hin/s\le 3/2+M,\qquad
 s/\hin\le 2(1+M/\hin)\le 2(1+M),
\]
since $\hin,s\ge1$.
\end{proof}

\section{Gaussian suprema and quantiles}\label{sa:gaussian}

\subsection{Concentration of the supremum}

For a distribution function $F$, let $q_F(p)=\inf\{x:F(x)\ge p\}$ and
$\omega_F(h)=\sup_x\{F(x+h)-F(x-)\}$.

\begin{lemma}\label{l:ac}
Let $G$ be a separable centered Gaussian process on $\mathcal T$ with
$d(t,u)=\{\V(G(t)-G(u))\}^{1/2}$. Suppose that for $0<\delta\le1$,
\[
 N(\delta,\mathcal T,d)\le (A/\delta)^v,\qquad
 c_0\le \V G(t_0)\le \sup_t\V G(t)\le M^2
\]
for some $t_0\in\mathcal T$ and $c_0>0$. Write $V=\sup_t|G(t)|$ and
$F(x)=\PP(V\le x)$. For each compact interval $I\subset(0,1)$,
uniformly over these processes with common bounds,
\begin{align}
 \omega_F(h)&\longrightarrow0,\label{eq:acnorm}\\
 \sup_{p\in I}\{q_F(p+h)-q_F(p-h)\}&\longrightarrow0
 \qquad(h\downarrow0).\label{eq:acquant}
\end{align}
\end{lemma}

\begin{proof}
Choose $\delta_j=2^{-j}\delta$ and nets $T_j$ containing $t_0$ with
$|T_j|\le C\delta_j^{-v}$. Let $\pi_j t\in T_j$ satisfy
$d(t,\pi_j t)\le\delta_j$, and put $V_\delta=\max_{t\in T_0}|G(t)|$.
For centered Gaussian variables $Y_1,\ldots,Y_k$ with
$\max_j\E Y_j^2\le\sigma^2$,
\[
 \E\max_{j\le k}|Y_j|
 \le\inf_{r>0}\left\{\frac{\log(2k)}r+\frac{r\sigma^2}{2}\right\}
 =\sigma\sqrt{2\log(2k)}.
\]
Since $d(\pi_{j+1}t,\pi_jt)\le2\delta_j$, telescoping gives
\begin{align}
 \E(V-V_\delta)
 &\le\sum_{j\ge0}\E\sup_t|G(\pi_{j+1}t)-G(\pi_jt)|\notag\\
 &\le C\sum_{j\ge0}\delta_j\sqrt{\log(2|T_j||T_{j+1}|)}
 \le C\delta\sqrt{\log(C/\delta)}.\label{eq:enet}
\end{align}
One may first telescope over finite subsets and then take a countable
separating set. Taking $\delta=1$ also gives $\E V\le C$.

Represent $V_\delta=\max_{j\le k}a_j'Z$ with $Z\sim N(0,I_m)$ and
$k\le 2|T_0|$. Include both signs and remove zero and duplicate vectors.
For $x>0$, define
\[
 P_x=\bigcap_{j\le k}\{z:a_j'z\le x\},\qquad
 F_j(x)=P_x\cap\{z:a_j'z=x\},\quad n_j=\frac{a_j}{\|a_j\|_2}.
\]
Write $u_j=x/\|a_j\|_2$, let $\varphi_m$ be the standard normal
density in dimension $m$, and put
$S_j(x)=\int_{F_j(x)}\varphi_m(z)\,d\mathcal H^{m-1}(z)$.
Ties among the distinct forms have probability zero. On the set
where $a_j'Z$ is maximal, integrate first along $n_j$ to obtain
\begin{align*}
 \PP\{x<V_\delta\le y\}
 &=\sum_{j\le k}\int_{x/\|a_j\|_2}^{y/\|a_j\|_2}
      S_j(r\|a_j\|_2)\,dr
 =\int_x^y\sum_{j\le k}\frac{S_j(t)}{\|a_j\|_2}\,dt .
\end{align*}
Thus the density at $x$ is $x^{-1}\sum_j u_jS_j(x)$ almost everywhere.
For $H=\sqrt{2\log(2k)}>1$, $S_j(x)\le\varphi_1(u_j)$ gives
\[
 \sum_{u_j>H}u_jS_j(x)\le k H\varphi_1(H)\le C H.
\]
For each facet with $u_j\le H$, take the set
$D_j=\{z+rn_j:z\in\operatorname{relint} F_j(x),\ 0<r<1/H\}$.
The projection of $z+rn_j$ onto $P_x$ is $z$, since
$n_j'(w-z)\le0$ for every $w\in P_x$. Thus the $D_j$ are disjoint.
The lower-dimensional faces have zero surface measure. It follows that
\begin{align*}
 1&\ge \sum_{u_j\le H}\int_{D_j}\varphi_m(y)\,dy
 =\sum_{u_j\le H}S_j(x)\int_0^{1/H}e^{-ru_j-r^2/2}\,dr
 \ge \frac{e^{-2}}H\sum_{u_j\le H}S_j(x),\\
 \frac1x\sum_j u_j S_j(x)&\le\frac{CH+e^2H^2}{x}
 \le\frac{C\log(2k)}{x}.
\end{align*}
For $0<h<1/4$ take $\delta=h^2$. By \eqref{eq:enet},
\begin{align*}
 \sup_{x>\sqrt h}\PP\{x\le V\le x+h\}
 &\le \frac{\E(V-V_\delta)}h
  +\sup_{x>\sqrt h}\int_{x-h}^{x+h}\frac{C\log(2k)}{t}\,dt\\
 &\le C h\sqrt{\log(C/h)}+C\sqrt h\log(C/h),\\
 \sup_{x\le\sqrt h}\PP\{x\le V\le x+h\}
 &\le \PP\{|G(t_0)|\le\sqrt h+h\}
 \le \frac{2(\sqrt h+h)}{\sqrt{2\pi c_0}} .
\end{align*}
This proves \eqref{eq:acnorm}.

For \eqref{eq:acquant}, fix $B<\infty$ and $\eps>0$. Project $G$
onto the Gaussian span of $\{G(t):t\in T_0\}$. In an orthonormal
basis of that span,
\[
 G(t)=b_t'Z_0+R(t),\qquad Z_0\sim N(0,I_r),\quad
 R\perp\!\!\!\perp Z_0,\quad 1\le r\le |T_0|.
\]
The projection is a contraction in $L^2$, so $d_R\le d$,
$R|_{T_0}=0$ and $\sup_t\|b_t\|_2\le M$. Choose $\delta$ so that
the last bound in \eqref{eq:enet} is at most $\eps/8$.
The same telescoping sum applied to $R$ yields
$\PP(\|R\|_{\mathcal T}<\eps/4)\ge1/2$.
Set $e=b_{t_0}/\|b_{t_0}\|_2$, $a=\sup_t|b_t'e|\ge\sqrt{c_0}$,
$z_x=(x+\eps/2)e/a$ and $r_0=\eps/(4M)$. Then
\[
 |V-(x+\eps/2)|\le M\|Z_0-z_x\|_2+\|R\|_{\mathcal T}.
\]
With $L=(B+\eps/2)/\sqrt{c_0}$ and $D=\lceil C\delta^{-v}\rceil$,
independence gives, uniformly for $0\le x\le B$,
\begin{align}
 F(x+\eps)-F(x)
 &\ge \tfrac12\PP(\|Z_0-z_x\|_2<r_0)\notag\\
 &\ge \tfrac12 e^{-(L+r_0)^2/2}
  \min_{1\le j\le D}
  \frac{\operatorname{vol}_j(B_j(0,r_0))}{(2\pi)^{j/2}}
 =:m_{B,\eps}>0.\label{eq:intervalmass}
\end{align}
Here $B_j(0,r_0)$ is the Euclidean ball in $\R^j$.
For all sufficiently small $h$ and $p\in I$, Markov's inequality
gives $0\le q_F(p-h)\le q_F(p+h)\le 2\E V/(1-\sup I)\le B$ for
a common $B$. By continuity $F(q_F(u))=u$ for $u\in(0,1)$, whence
\[
 2h<m_{B,\eps}
 \quad\Longrightarrow\quad
 F(q_F(p-h)+\eps)>p+h
 \quad\Longrightarrow\quad q_F(p+h)-q_F(p-h)\le\eps .
\]
\end{proof}

\subsection{Inversion with a random critical value}\label{sa:invert}

Write $F\sim_{r,e}H$ for the two inequalities
\[
 F(z+r)\ge H(z)-e,\qquad H(z+r)\ge F(z)-e
 \qquad(z\in\R).
\]
For $r,e,u,v\ge0$,
\begin{align}
 F\sim_{r,e}H,\quad H\sim_{u,v}J
 &\quad\Longrightarrow\quad F\sim_{r+u,e+v}J,\label{eq:compose}\\
 F\sim_{r,e}H
 &\quad\Longrightarrow\quad
 \omega_F(h)\le\omega_H(h+2r)+2e.\label{eq:transfer}
\end{align}
The second implication follows by subtracting
$F(x-)\ge H((x-r)-)-e$ from $F(x+h)\le H(x+h+r)+e$.
Also, for $0<r\le1$, a linear ramp decreasing from one to zero on
$[z,z+r]$ has Lipschitz constant $1/r$. Consequently, if $F,H$
are the laws of two norms induced by probability laws $P_1,P_2$,
\begin{equation}\label{eq:BLramp}
 F\sim_{r,\,d_{\rm BL}(P_1,P_2)/r}H .
\end{equation}

Let $X$ have distribution $F$, and let $\widehat F$ be any random
distribution function constructed from the same sample. On the event
$\mathcal E_n=\{F\sim_{r_n,e_n}\widehat F\}$ with
$0<e_n<\min(p,1-p)$, right continuity gives
\begin{align*}
 F(q_{\widehat F}(p)+r_n)&\ge\widehat F(q_{\widehat F}(p))-e_n\ge p-e_n,\\
 \widehat F(q_F(p+e_n)+r_n)&\ge F(q_F(p+e_n))-e_n\ge p .
\end{align*}
It follows on $\mathcal E_n$ that
\begin{equation}\label{eq:qsandwich}
 q_F(p-e_n)-r_n\le q_{\widehat F}(p)\le q_F(p+e_n)+r_n .
\end{equation}
The inequalities hold pathwise for a conditional target $F$ as well.
For deterministic $F$ and any random adjustment $D_n$,
\begin{equation}\label{eq:coverlower}
 \PP\{X\le q_{\widehat F}(p)+D_n\}
 \ge p-e_n-\PP(\mathcal E_n^c)-\PP(D_n<r_n).
\end{equation}
Indeed, $X\le q_F(p-e_n)$ implies coverage on
$\mathcal E_n\cap\{D_n\ge r_n\}$. If $|D_n|\le a_n$, the endpoints
in \eqref{eq:qsandwich} shift by at most $a_n$. With $b_n=r_n+a_n$,
\[
 F(q_F(p-e_n)-b_n)\ge p-e_n-\omega_F(b_n),\qquad
 F(q_F(p+e_n)+b_n)\le p+e_n+\omega_F(b_n),
\]
where $F(q_F(u)-)\le u\le F(q_F(u))$. Thus
\begin{equation}\label{eq:coverexact}
 \begin{aligned}
 &\big|\PP\{X\le q_{\widehat F}(p)+D_n\}-p\big|\\
 &\hspace{1cm}\le e_n+\omega_F(b_n)+\PP(\mathcal E_n^c)+\PP(|D_n|>a_n).
 \end{aligned}
\end{equation}
For $D_n=\op(1)$ take $a_n\downarrow0$ slowly enough that the last
term is $o(1)$. The same deterministic choice is available uniformly
whenever the convergence in probability is uniform.

\section{Gaussian approximation and covariance estimation}\label{sa:character}
\subsection{Proof of Theorem~\ref{t:character}}

Fix a sequence in $\mathcal P_{NT}$. We extend the score maps linearly
to $h\in\F-\F$ and their covariance kernels bilinearly. Write
$\widetilde X=X/s$, including $\widetilde X^*=X^*/s$, and define
\begin{equation}\label{eq:metric}
 d_n(f,g)=\rho(f,g)+
 \frac{\sqrt T\|a(f)-a(g)\|_2+\sqrt N\|d(f)-d(g)\|_2}{s}.
\end{equation}
Let $J_\delta$ be a $d_n$-net with projection $\pi_\delta$ and put
$\omega_{\delta,n}(X)=\sup_{d_n(f,g)\le\delta}|X(f)-X(g)|$.
By intersecting covers of radius $\delta/6$ for the three terms
in \eqref{eq:metric}, we can take $|J_\delta|\le C\delta^{-C}$
for $0<\delta\le1$.

For $1\le p<\infty$, we use
\begin{equation}\label{eq:chmod}
 \sup_n\|\nk X\|_p<\infty,\qquad
 \lim_{\delta\downarrow0}\limsup_n
       \|\omega_{\delta,n}(X)\|_p=0
\end{equation}
for each of
\[
 \widetilde A,\ \widetilde D,\ W,\ \widetilde R,\ \widetilde C,\,
 \widetilde S,\ \widetilde R^*,\ \widetilde C^*,\ W^*,\ G_K/s .
\]
The norms integrate over the data and any multipliers. For the first
six processes apply Lemma~\ref{l:mod} to $\sqrt T a/s$, $\sqrt N d/s$
and $w$, and use \eqref{eq:sum} and \eqref{eq:identity}. For the
next three, the exact expansions are
\begin{align*}
 \widetilde R^*
 &=\frac1{\sqrt N}\sum_i\xi_i\frac{\sqrt T a_i}{s}
       +\frac{W^{\xi,1}}s-\bar\xi\widetilde R,\\
 \widetilde C^*
 &=\frac1{\sqrt T}\sum_t\eta_t\frac{\sqrt N d_t}{s}
       +\frac{W^{1,\eta}}s-\bar\eta\widetilde C,\\
 W^*&=W^{\xi,\eta}-\bar\xi W^{1,\eta}-\bar\eta W^{\xi,1}
                         +\bar\xi\bar\eta W .
\end{align*}
Use Lemma~\ref{l:mod}, H\"older's inequality and
$\|\bar\xi\|_{2p}\lesssim_p N^{-1/2}$,
$\|\bar\eta\|_{2p}\lesssim_p(b/T)^{1/2}$.

For a positive semidefinite kernel $B$, write
$d_B^2(f,g)=B(f,f)+B(g,g)-2B(f,g)$.
For $Y_t=\sqrt N d_t(f-g)/s$ or $Y_t=w_{1t}(f-g)/s$,
\[
 |\cov(Y_0,Y_k)|
 \le C\min\{d_n(f,g)^2,e^{-c|k|}\}
 \le C d_n(f,g)e^{-c|k|/2}.
\]
For $w_{1t}$ the mixing bound holds given $U_1$ and the second
moment bound follows from $\|w_{11}(f-g)\|_2\le\rho(f,g)$.
Thus \eqref{eq:cov} and $K\preceq Q\preceq2K$ imply
\[
 s^{-2}d_K^2(f,g)\le s^{-2}d_Q^2(f,g)
 \lesssim d_n(f,g)^2+\sum_{k\in\mathbb Z}d_n(f,g)e^{-c|k|/2}
 \lesssim d_n(f,g).
\]
The last inequality uses bounded diameter. For $2^{-j_0}\asymp\delta$,
Gaussian maximal inequalities on successive dyadic nets give
\[
 \|\omega_{\delta,n}(G_K/s)\|_p
 \lesssim_p \sum_{j\ge j_0} 2^{-j/2}
       \sqrt{1+\log(|J_{2^{-j}}|\,|J_{2^{-j-1}}|)}
 \lesssim_p \sqrt{\delta\log(e/\delta)} .
\]
Starting the same sum at a fixed mesh and using $G_K(0)=0$
gives the first bound in \eqref{eq:chmod} for a separable version.

Write $U=(U_i)_{i\le N}$ and $\Gamma=(\Gamma_t)_{t\le T}$.
Let $\mathcal A_R=\sigma(\Gamma)$, $\mathcal A_C=\sigma(U)$,
and let $\mathcal A_W$ be the trivial field. For $X=R,C,W$, set
\[
 B_X(f,g)=\E[\widetilde X(f)\widetilde X(g)\mid\mathcal A_X],
 \qquad \widehat B_X(f,g)=
 \estar[\widetilde X^*(f)\widetilde X^*(g)]=\widehat K_X(f,g)/s^2 .
\]
Since $\E[\widetilde X\mid\mathcal A_X]=0$, orthogonality yields
\begin{equation}\label{eq:chpop}
 K/s^2=\E B_R+\E B_C-B_W,\qquad Q/s^2=\E B_R+\E B_C .
\end{equation}
We first prove
\begin{equation}\label{eq:chconsistent}
 \max_{X\in\{R,C,W\}}
 \E\|\widehat B_X-B_X\|_{\max}^2\to0 .
\end{equation}

For fixed $\delta$ write $J=J_\delta$ and $X_J=(X(f))_{f\in J}$.
Lemma~\ref{l:compare} applied to the two lists in
Lemma~\ref{l:three} gives, for $X=R,C$,
\[
 b_{X,J}:=d_{\rm BL}\{\mathcal L(\widetilde X_J\mid\mathcal A_X),
                       \mathcal L^*(\widetilde X_J^*)\}
   \to_p0 .
\]
For $X=W$ this follows from \eqref{eq:prod} since $s\ge1$.
Let $[x]_M=(-M)\vee(x\wedge M)$, $M\ge1$. For $f,g\in J$
the function $x\mapsto[x(f)]_M[x(g)]_M$ has supremum norm
at most $M^2$ and Lipschitz constant at most $2M$. Since
$|xy-[x]_M[y]_M|\le M^{-2}\max(|x|,|y|)^4$, we have
\begin{align*}
 \Big\|\max_{f,g\in J}|(\widehat B_X-B_X)(f,g)|\Big\|_2
 &\le 2M^2\|b_{X,J}\|_2\\
 &\quad+M^{-2}\big(\|\nk{\widetilde X}\|_8^4+
                      \|\nk{\widetilde X^*}\|_8^4\big).
\end{align*}
First let $n\to\infty$ and then $M\to\infty$, using
$b_{X,J}\le2$ and \eqref{eq:chmod}. For the extension to $\F$,
\begin{align*}
 &\sup_{f,g}|Y(f)Y(g)-Y(\pi_\delta f)Y(\pi_\delta g)|
 \le 2\nk Y\omega_{\delta,n}(Y),\\
 &\big\|\nk Y\omega_{\delta,n}(Y)\big\|_2
 \le\|\nk Y\|_4\,\|\omega_{\delta,n}(Y)\|_4 .
\end{align*}
Apply conditional Jensen to $Y=\widetilde X,\widetilde X^*$,
then let $\delta\downarrow0$ in \eqref{eq:chmod}. This proves
\eqref{eq:chconsistent}.

Put $D_X=B_X-\E B_X$ for $X=R,C$. Equations
\eqref{eq:chpop}--\eqref{eq:chconsistent} give
\[
 L_n:=\frac{\widehat K_0-K}{s^2}=D_R+D_C+E_n,
 \qquad \E\|E_n\|_{\max}^2=o(1).
\]
The two kernels $D_R,D_C$ are independent, and
$\E\|L_n\|_{\max}^4=O(1)$ by Jensen and \eqref{eq:chmod}.
We claim that (ii) is equivalent to
\begin{equation}\label{eq:chconcentration}
 r_n:=\sup_{h\in\F-\F}
 \{\V(B_R(h,h))+\V(B_C(h,h))\}\to0 .
\end{equation}
Indeed, (ii) implies $\E\|L_n\|_{\max}^2\to0$. For $h=f-g$,
\begin{align*}
 \V(B_R(h,h))+\V(B_C(h,h))
 &=\E|(D_R+D_C)(h,h)|^2\\
 &\le16\E\|L_n-E_n\|_{\max}^2=o(1).
\end{align*}
Conversely, $0\in\F$ and
$2D_X(f,g)=D_X(f,f)+D_X(g,g)-D_X(f-g,f-g)$ imply
\[
 \E\max_{f,g\in J}|D_X(f,g)|^2
 \le\sum_{f,g\in J}\E|D_X(f,g)|^2\le(9/4)|J|^2r_n .
\]
The product bound above and \eqref{eq:chmod} now give
$\E\|D_X\|_{\max}^2\to0$ for each $X=R,C$, proving (ii).

We next derive the two identities behind (iii). For $h\in\F-\F$
write $X_0=X(h)/s$ and $b_X=B_X(h,h)$. Uniformly in $h$,
\begin{align}
 \kappa_4(S_0)
 &=3\V(b_R)+12\E[\cov(D_0,W_0\mid U)^2]+o(1)
       \label{eq:chfour}\\
 &=3\V(b_C)+12\E[\cov(A_0,W_0\mid\Gamma)^2]+o(1).
       \notag
\end{align}
To justify the conditional moment expansions, consider the two vectors
\begin{align*}
 (A_0,W_0)'&=N^{-1/2}\sum_i
  \left(\frac{\sqrt T a_i(h)}s,
        \frac{\sum_t w_{it}(h)}{s\sqrt T}\right)',\\
 (D_0,W_0)'&=T^{-1/2}\sum_t
  \left(\frac{\sqrt N d_t(h)}s,
        \frac{\sum_i w_{it}(h)}{s\sqrt N}\right)' .
\end{align*}
Given $\Gamma$, the first list is centered and i.i.d.
Given $U$, the second is centered and stationary, with absolute
regularity coefficients bounded by $C(N+1)e^{-ck}$. The summands have
bounded unconditional moments of every fixed order, uniformly in $h$.
For the residual coordinates this follows from
\[
 \left\|T^{-1/2}\sum_t w_{it}(h)\right\|_p\lesssim_p1,\qquad
 \left\|N^{-1/2}\sum_i w_{it}(h)\right\|_p\lesssim_p1
\]
by Lemma~\ref{l:moment} conditional on $U_i$ and on $\Gamma_t$,
respectively.

For either vector $Y$ with its conditioning field $\mathcal A$,
let $Y^*$ denote the centered multiplier sum from
Lemma~\ref{l:compare}. Conditional on the sample of latent variables,
$Y^*$ is Gaussian with covariance $\Sigma^*=\estar[Y^*(Y^*)']$.
For these latent sums $\estar$ integrates only the multipliers.
The fixed-dimensional part of the lemma yields
$b_Y=d_{\rm BL}\{\mathcal L(Y\mid\mathcal A),\mathcal L^*(Y^*)\}
\to_p0$. For each fixed $p$, the multiplier expansion used in
\eqref{eq:chmod} gives
$\|\|Y\|_\infty\|_p+\|\|Y^*\|_\infty\|_p\lesssim_p1$.
For any monomial $P$ of degree $j\le4$, clipping its arguments at
$M$ gives
\begin{align*}
 \|\E[P(Y)\mid\mathcal A]-\estar P(Y^*)\|_4
 &\le C_j M^j\|b_Y\|_4\\
 &\quad+M^{-1}\big(\|\|Y\|_\infty\|_{4j+4}^{j+1}
                 +\|\|Y^*\|_\infty\|_{4j+4}^{j+1}\big)=o(1)
\end{align*}
in the successive limits $n\to\infty$ and $M\to\infty$.
The comparison applies to every deterministic sequence $h=h_n$,
which gives uniformity in $h$.

Let $\Sigma=\E[YY'\mid\mathcal A]$. The degree-two bound gives
$\|\Sigma_{ij}-\Sigma^*_{ij}\|_4=o(1)$. Replacing products of
entries costs $o(1)$ in $L^2$ by H\"older's inequality.
The third and fourth Gaussian moment formulas therefore give
\begin{align*}
 \E[Y_iY_jY_k\mid\mathcal A]&=o_{L^2}(1),\\
 \E[Y_iY_jY_kY_l\mid\mathcal A]
 &=\Sigma_{ij}\Sigma_{kl}+\Sigma_{ik}\Sigma_{jl}
   +\Sigma_{il}\Sigma_{jk}+o_{L^2}(1).
\end{align*}
Here $o_{L^2}(1)$ denotes an error with vanishing $L^2$ norm.
Since $A_0$ is independent of $\Gamma$ and $D_0$ of $U$,
$\kappa_4(A_0)=o(1)$ and $\kappa_4(D_0)=o(1)$.

Expand $S_0=D_0+R_0$ given $\Gamma$. The preceding formulas imply
$\E[R_0^3\mid\Gamma]=o_{L^2}(1)$ and
$\E[R_0^4\mid\Gamma]=3b_R^2+o_{L^2}(1)$. Hence
\begin{align*}
 \E S_0^4
 &=\E D_0^4+6\E D_0^2b_R+4\E\{D_0\E[R_0^3\mid\Gamma]\}
    +3\E b_R^2+o(1),\\
 3(\E S_0^2)^2
 &=3(\E D_0^2)^2+6\E D_0^2\E b_R+3(\E b_R)^2,\\
 \kappa_4(S_0)&=3\V(b_R)+6\cov(D_0^2,b_R)+o(1).
\end{align*}
Since $b_R=\E[(A_0+W_0)^2\mid\Gamma]$ and $D_0$ is independent of
$U$, conditioning in the opposite direction gives
\begin{align*}
 \cov(D_0^2,b_R)
 &=\cov(D_0^2,A_0^2)+2\cov(D_0^2,A_0W_0)+\cov(D_0^2,W_0^2)\\
 &=2\E\{A_0\E[D_0^2W_0\mid U]\}
     +\E[\cov(D_0^2,W_0^2\mid U)]\\
 &=2\E[\cov(D_0,W_0\mid U)^2]+o(1).
\end{align*}
The first term in the second line is $o(1)$ by the third moment
bound. The fourth moment formula supplies the factor two in the last
line. For $S_0=A_0+C_0$ the same expansion gives
\begin{align*}
 \kappa_4(S_0)&=3\V(b_C)+6\cov(A_0^2,b_C)+o(1),\\
 \cov(A_0^2,b_C)
 &=2\E\{D_0\E[A_0^2W_0\mid\Gamma]\}
     +\E[\cov(A_0^2,W_0^2\mid\Gamma)]\\
 &=2\E[\cov(A_0,W_0\mid\Gamma)^2]+o(1).
\end{align*}
This proves \eqref{eq:chfour}. Adding the two inequalities obtained
by dropping the squares gives $3r_n\le2\Delta_{NT}+o(1)$.
Thus (iii) implies (ii).

Suppose now that (ii) holds. On $J=J_\delta$ write
$V_R=(\E B_R)_J$, $V_D=\cov(\widetilde D_J)$, and
$\mathcal N(V)$ for a centered normal law with covariance $V$.
For fixed dimension $m$ and $Z\sim N(0,I_m)$,
\begin{equation}\label{eq:fgcoupling}
 d_{\rm BL}\{\mathcal N(V),\mathcal N(V')\}
 \le \E\|(V^{1/2}-(V')^{1/2})Z\|_2
 \le\|V^{1/2}-(V')^{1/2}\|_{\rm F}.
\end{equation}
The square root is continuous also at singular positive semidefinite
matrices. By \eqref{eq:chconsistent} and \eqref{eq:chconcentration},
$\|(\widehat B_R)_J-V_R\|_{\max}\to_p0$. Consequently,
\begin{align*}
 &\E d_{\rm BL}\{\mathcal L(\widetilde R_J\mid\Gamma),
                        \mathcal N(V_R)\}\\
 &\quad\le\E b_{R,J}
   +\E d_{\rm BL}\{\mathcal N((\widehat B_R)_J),\mathcal N(V_R)\}
   =o(1).
\end{align*}
Apply Lemma~\ref{l:compare} to $\sqrt N d_t/s$ on $J$ with trivial
conditioning field. The same clipped second moment bound as in
\eqref{eq:chconsistent} gives consistency of its multiplier covariance
for $V_D$. Therefore $d_{\rm BL}\{\mathcal L(\widetilde D_J),
\mathcal N(V_D)\}=o(1)$.

Translation and convolution with a probability measure preserve the
unit bounded Lipschitz class. Since $\widetilde D_J$ is fixed given
$\Gamma$ and $K_J/s^2=V_D+V_R$,
\begin{align*}
 &d_{\rm BL}\{\mathcal L(\widetilde S_J),\mathcal N(K_J/s^2)\}\\
 &\quad\le\E d_{\rm BL}\{\mathcal L(\widetilde R_J\mid\Gamma),
                      \mathcal N(V_R)\}
       +d_{\rm BL}\{\mathcal L(\widetilde D_J),\mathcal N(V_D)\}
       =o(1).
\end{align*}
Extending a net vector to $f$ by its value at $\pi_\delta f$ adds
at most $\E\omega_{\delta,n}(\widetilde S)+
\E\omega_{\delta,n}(G_K/s)$ to this bound. Equation~\eqref{eq:chmod}
then implies (i).

Finally, write $b=d_{\rm BL}\{\mathcal L(\widetilde S),
\mathcal L(G_K/s)\}$. The Gaussian increment has the same variance
as $S_0$. For $M\ge1$, $x\mapsto[x(f)-x(g)]_M^4$ has supremum norm
at most $M^4$ and Lipschitz constant at most $8M^3$. Hence
\[
 \Delta_{NT}\le 8M^4 b+
 \frac{64}{M^2}\big(\E\nk{\widetilde S}^6+\E\nk{G_K/s}^6\big).
\]
Under (i), first let $n\to\infty$ and then $M\to\infty$ to get (iii).
\hfill$\square$

\subsection{Gaussian limits under complete degeneracy}\label{sa:diffuse}

Suppose $a(f)=d(f)=0$ for every $f\in\F$. Then $s=1$ and
$S=C=W$. We derive a criterion involving the covariance between
the interactions of two units. For $h\in\F-\F$ define
\begin{align*}
 V_h(u)&=T^{-1/2}\sum_{t=1}^T v_h(u,\Gamma_t),&
 L_h(u,u')&=\E_\Gamma[V_h(u)V_h(u')],\\
 Y_{i,h}&=T^{-1/2}\sum_{t=1}^T w_{it}(h),&
 m_h(u)&=\E[Y_{i,h}^2\mid U_i=u].
\end{align*}
We suppress the dependence on $T$. Since
$\E[Y_{i,h}\mid U_i,\Gamma]=V_h(U_i)$, conditional Jensen's
inequality and the mixing bound give, uniformly in $h$ for almost
every $u$,
\[
 0\le L_h(u,u)\le m_h(u)\le C\sum_{k\in\mathbb Z}e^{-c|k|}<\infty .
\]
Separate centering implies
$\int L_h(u,u')\,dP_U(u')=0$. For $i\ne j$, conditional independence
of the idiosyncratic paths yields
\[
 \E[Y_{i,h}Y_{j,h}\mid U]
 =\E_\Gamma[V_h(U_i)V_h(U_j)]=L_h(U_i,U_j).
\]
Thus the second conditional variance in \eqref{eq:chfour} equals
\[
 b_C=\frac1N\sum_i m_h(U_i)+\frac2N\sum_{i<j}L_h(U_i,U_j).
\]
For distinct unordered pairs, conditioning on a shared unit, if any,
makes the covariance of their summands zero. The two sums are
uncorrelated for the same reason. Consequently,
\begin{align*}
 \V(b_C)
 &=\frac{\V(m_h(U_1))}{N}+
    \frac{4}{N^2}\binom N2\E L_h(U_1,U_2)^2,\\
 \kappa_4(S(h))
 &=3\V(b_C)+o(1)=6\E L_h(U_1,U_2)^2+o(1).
\end{align*}
Both remainders are uniform in $h$ and the second line uses $A=0$.
By Theorem~\ref{t:character},
\begin{equation}\label{eq:paircondition}
 d_{\rm BL}\{\mathcal L(S),\mathcal L(G_K)\}\to0
 \quad\Longleftrightarrow\quad
 \sup_{h\in\F-\F}\E L_h(U_1,U_2)^2\to0 .
\end{equation}
The interaction variance $\E L_h(U_1,U_1)$ can stay positive.
For a related fourth-moment criterion for independent inputs,
see \citet{deJong1987}.

In Example~\ref{ex:group} put $U_i=(J_i,A_i)$ and take
$Z_{it}=(J_i/m,A_i\Gamma_{t,J_i})$. The class
$f_x(z)=z_2\1\{z_1\le x\}$ is of VC type with common bounds and
$e_{it}=0$. Coupling at the first refresh gives
$\beta_\Gamma(k)\le r^k$. Write
$\omega_T^2=1+2\sum_{k=1}^{T-1}(1-k/T)r^k\to
\omega^2=(1+r)/(1-r)$. Then
\[
 \E[\Gamma_{t,j}\Gamma_{t+k,j'}]=r^{|k|}\1\{j=j'\},\qquad
 K(f_x,f_y)=\omega_T^2\frac{\lfloor m\min(x,y)\rfloor}{m}.
\]
For $h=f_x-f_y$ with $y\le x$ and $u=(j,a),u'=(j',a')$,
\begin{align*}
 L_h(u,u')&=aa'\omega_T^2\1\{j=j',\ y<j/m\le x\},\\
 \E L_h(U_1,U_2)^2
 &=\omega_T^4\frac{\lfloor mx\rfloor-\lfloor my\rfloor}{m^2}
 \le\omega_T^4/m .
\end{align*}
Equality holds at $(1,0)$. For standard Brownian motion $B$,
$G_K\stackrel{d}{=}\{\omega_T B(\lfloor mx\rfloor/m)\}_{x\in[0,1]}$.
If $m\to\infty$, \eqref{eq:paircondition} and path continuity give
\[
 \{\scale\,\bar f_x:0\le x\le1\}\Rightarrow
 \{\omega B(x):0\le x\le1\}
 \quad\text{in }\ell^\infty[0,1].
\]
Here $K(f_1,f_1)\to\omega^2>0$ and all variation comes from the
interaction. For fixed $m$, the fourth cumulant at $x=1$ tends to
$6\omega^4/m>0$, so Gaussian approximation fails.

\section{The Gaussian confidence band}\label{sa:fit}
\subsection{Proof of Theorem~\ref{t:gb}}

Let $I_1,\ldots,I_m$ be the date blocks and define
\[
 l(f)=\left(\sqrt{T/N}\,(\widehat a_i(f))_{i\le N}',
       \sqrt{N/T}\,\Big(\sum_{t\in I_j}\widehat d_t(f)\Big)_{j\le m}'
       \right)' .
\]
Then $\widehat Q(f,g)=l(f)'l(g)$. A kernel $M$ is feasible in
\eqref{eq:fit} if and only if
\begin{equation}\label{eq:fgrepresent}
 M(f,g)=l(f)'H l(g),\qquad I/2\preceq H\preceq I .
\end{equation}
Indeed, for $x=\sum_i a_i l(f_i)$ and $y=\sum_j b_j l(g_j)$ put
$B(x,y)=\sum_{i,j}a_i b_j M(f_i,g_j)$. Feasibility gives
\[
 \tfrac12\|x\|_2^2\le B(x,x)\le\|x\|_2^2,\qquad
 |B(x,y)|^2\le B(x,x)B(y,y)\le\|x\|_2^2\|y\|_2^2.
\]
Thus a representation of zero contributes zero to $B$.
Represent $B$ on the span of the $l(f)$ and extend by $I/2$ on
its orthogonal complement. Conversely, \eqref{eq:fgrepresent}
implies both inequalities by evaluating $x'Hx$.

Let $L(H)=\sup_{f,g}|l(f)'Hl(g)-\widehat K_0(f,g)|$. On the
compact matrix interval in \eqref{eq:fgrepresent},
\[
 |L(H)-L(H')|\le\sup_f\|l(f)\|_2^2\,\|H-H'\|_{\rm op}.
\]
Pointwise measurability reduces the supremum to a countable
determining set. For each $j\ge1$, let $H_j$ minimize
$L(H)+j^{-1}\|H\|_{\rm F}^2$ on this interval. The minimizer
is unique by strict convexity and measurable by minimization on
successively finer finite nets. If $H_0$ minimizes $L$, then
\[
 0\le L(H_j)-L(H_0)\le
 j^{-1}(\|H_0\|_{\rm F}^2-\|H_j\|_{\rm F}^2).
\]
Every limit point is therefore the unique minimizer of smallest
Frobenius norm. Write $\widehat H=\lim_jH_j$. For $Z\sim N(0,I_{N+m})$
independent of the data, a measurable version of each simulated
coordinate is $\widehat G(f)=l(f)'\widehat H^{1/2}Z$.

Fix any sequence in \eqref{eq:gclass}. By Theorem~\ref{t:character}
and \eqref{eq:chconsistent},
\begin{align*}
 u_n&=s^{-2}\|\widehat K_0-K\|_{\max}=\op(1),\\
 v_n&=s^{-2}\|\widehat Q-Q\|_{\max}
 \le u_n+s^{-2}\|\widehat K_W-K_W\|_{\max}=\op(1).
\end{align*}
To approximate $K$ by a feasible sample kernel, take the net
$J=J_\delta$ of Appendix~\ref{sa:character} and put
$B=Q_J/s^2$, $\widehat B=\widehat Q_J/s^2$.
Apply \eqref{eq:fgrepresent} to the columns of $B^{1/2}$, using
\eqref{eq:order}, to obtain
\[
 K_J/s^2=B^{1/2}H_JB^{1/2},\qquad I/2\preceq H_J\preceq I .
\]
For $D_\delta=\widehat B^{1/2}H_J\widehat B^{1/2}$ we have
$\widehat B/2\preceq D_\delta\preceq\widehat B$ and
\begin{align*}
 \|D_\delta-K_J/s^2\|_{\rm op}
 &\le (\|\widehat B^{1/2}\|_{\rm op}+\|B^{1/2}\|_{\rm op})
           \|\widehat B^{1/2}-B^{1/2}\|_{\rm op}=\op(1).
\end{align*}
Here $\|\widehat B-B\|_{\rm op}\le |J|v_n$ and
$\|B\|_{\rm op}\le |J|\sup_f Q(f,f)/s^2=O_\delta(1)$.
Apply \eqref{eq:fgrepresent} again on the
span of $\{l(f):f\in J\}$ to extend $s^2D_\delta$ to a feasible
kernel $M_\delta$ on $\F$.

For $0\preceq M\preceq\widehat Q$, Cauchy--Schwarz gives
\begin{align*}
 |M(f,h)-M(g,h)|&\le d_{\widehat Q}(f,g)\sqrt{\widehat Q(h,h)},\\
 d_{\widehat Q}^2(f,g)/s^2
 &\le d_Q^2(f,g)/s^2+4v_n\le C d_n(f,g)+4v_n,\\
 \sup_h\widehat Q(h,h)/s^2&\le C+v_n .
\end{align*}
The same bounds hold for $M=K$ with $\widehat Q$ replaced by $Q$
and $v_n=0$. Projecting both arguments onto $J$ yields
\begin{align*}
 s^{-2}\|M_\delta-K\|_{\max}
 &\le\|D_\delta-K_J/s^2\|_{\max}
       +2\sqrt{(C\delta+4v_n)(C+v_n)}+2C\sqrt\delta .
\end{align*}
By optimality,
\begin{align*}
 s^{-2}\|\widehat K-K\|_{\max}
 &\le u_n+s^{-2}\|M_\delta-\widehat K_0\|_{\max}\\
 &\le 2u_n+s^{-2}\|M_\delta-K\|_{\max}
 \le C'\sqrt\delta+\op(1).
\end{align*}
Let $n\to\infty$ then $\delta\downarrow0$.
The same argument permits an objective gap of $\op(s^2)$.

Given the data, let $Z'$ be an independent copy of $Z$ and put
$G'(f)=l(f)'(I-\widehat H)^{1/2}Z'$. Then
\[
 \mathcal L^*(\widehat G+G')=\mathcal L^*(R^*+C^*),
 \qquad \E^*[\widehat G+G'\mid Z]=\widehat G .
\]
For $p(X)=\nk X$ or $p(X)=\omega_{\delta,n}(X)$,
conditional Jensen gives
\[
 \estar p(\widehat G/s)
 \le\estar p((R^*+C^*)/s)
 \le\estar p(\widetilde R^*)+\estar p(\widetilde C^*).
\]
The net bound and \eqref{eq:fgcoupling} imply
\begin{align*}
 &d_{\rm BL}\{\mathcal L^*(\widehat G/s),\mathcal L(G_K/s)\}\\
 &\quad\le \estar\omega_{\delta,n}(\widehat G/s)
       +\E\omega_{\delta,n}(G_K/s)
       +\|(\widehat K_J/s^2)^{1/2}-(K_J/s^2)^{1/2}\|_{\rm F}.
\end{align*}
For fixed $\delta$ the last term is $\op(1)$. By \eqref{eq:chmod}
the expectations of both moduli vanish in the iterated limit.
Markov's inequality and Theorem~\ref{t:character} give the required
conditional approximation.

Write $F_0,F,\widehat F$ for the distribution functions of
$\nk{G_K}/s$, $\nk S/s$ and, conditionally, $\nk{\widehat G}/s$.
For $0<\eta\le1$, a linear ramp from one to zero on $[x,x+\eta]$
gives
\begin{align*}
 \max\{\|F-F_0\|_\infty,\|\widehat F-F_0\|_\infty\}
 &\le\sup_x\{F_0(x+\eta)-F_0(x-\eta)\}+b_n/\eta ,
\end{align*}
where $b_n$ is the larger of the two bounded Lipschitz distances
to $\mathcal L(G_K/s)$. By \eqref{eq:gclass} some coordinate has
variance at least $v_0/2$ after scaling. The bound
$d_K/s\le C d_n^{1/2}$ gives the entropy condition of
Lemma~\ref{l:ac}. Since $b_n=\op(1)$, the left side is $\op(1)$.

Choose deterministic $e_n\downarrow0$ so that both errors are at
most $e_n$ on events with probability tending to one. For
$p=1-\alpha$, on these events
\[
 q_{F_0}(p-e_n)\le\scale h_G/s=q_{\widehat F}(p)
                   \le q_{F_0}(p+e_n).
\]
Continuity of $F_0$ and the deterministic endpoints imply
\[
 p-2e_n-o(1)\le\PP\{\nk S\le\scale h_G\}
                   \le p+2e_n+o(1).
\]
Also $\scale h_G/s\le\alpha^{-1}\estar\nk{\widehat G}/s=\Op(1)$.
Appendix~\ref{sa:mcerror} treats simulated quantiles.

We verify the sufficient conditions following
Theorem~\ref{t:gb}. For $Y_t(f)=\sqrt N d_t(f)/s$,
$|\cov(Y_0(f),Y_k(g))|\lesssim e^{-c|k|}$ uniformly. Hence
\[
 \frac N{s^2}\|K_{d,T}-K_d\|_{\max}
 \lesssim\frac1T\sum_k |k|e^{-c|k|}=O(T^{-1}).
\]
Under \eqref{eq:nd},
\begin{align*}
 \delta n &\le \sup_f\{TK_a(f,f)+NK_d(f,f)\}
                         \lesssim s^2\lesssim n,\\
 \sup_f K(f,f)/s^2 &\ge \delta n/s^2-O(T^{-1})\gtrsim1
\end{align*}
for all large $n$. Put
$V(f)=(NT)^{-1/2}\sum_{i,t}v_f(U_i,\Gamma_t)$.
Lemma~\ref{l:mod} applied to the separately centered class $v$
gives $\|\nk V\|_p\lesssim_p1$ for all fixed $p$. Thus
$\nk V/s=\op(1)$ on \eqref{eq:nd}.

More generally suppose $\nk V/s=\op(1)$. Uniform integrability
gives $\|\nk V/s\|_4=o(1)$. Fix $h\in\F-\F$ and let
$E_h=(s\scale)^{-1}\sum_{i,t}e_{it}(h)$,
$L_h=\E[E_h^2\mid U,\Gamma]$. Then
$\E[E_h\mid U,\Gamma]=0$. For $X=R,C$,
\begin{align*}
 &\|B_X(h,h)-\E[(\widetilde X(h)-V(h)/s)^2\mid\mathcal A_X]\|_2\\
 &\qquad\le\|V(h)/s\|_4
    \big(2\|\widetilde X(h)\|_4+\|V(h)/s\|_4\big)=o(1).
\end{align*}
Using $A_0=A(h)/s$, $D_0=D(h)/s$ and the vanishing conditional
mean of $E_h$ gives
\begin{align*}
 B_R(h,h)&=\V(A_0)+\E[L_h\mid\Gamma]+o_{L^2}(1),\\
 B_C(h,h)&=\V(D_0)+\E[L_h\mid U]+o_{L^2}(1).
\end{align*}
The errors are uniform in $h$. Conditional independence across
units gives
\[
 L_h=\frac1{s^2}\sum_{|k|<T}H_{k,h},\quad
 H_{k,h}=\frac1{NT}\sum_{i=1}^N\sum_{t\in\mathcal T_k}
     \E[e_{it}(h)e_{i,t+k}(h)\mid U,\Gamma],
\]
where $\mathcal T_k=\{t:1\le t\le T,\ 1\le t+k\le T\}$.
Each summand is a function of $(U_i,\Gamma_t,\Gamma_{t+k})$
bounded by $C e^{-c|k|}$ by absolute regularity of $\eps_{it}$.
Conditional on $\Gamma$ the $N$ row averages are independent.
After integration over $U$, the date averages involve pairs of
common shocks. Therefore
\begin{align*}
 \E\V(H_{k,h}\mid\Gamma)&\le C/N,\\
 \V(\E[H_{k,h}\mid\Gamma])
 &\le\frac CT\sum_{r=0}^{T-1}
          e^{-c(r-|k|)_+}\le\frac{C(1+|k|)}T .
\end{align*}
For every integer $m\ge1$,
\[
 \sup_h\|L_h-\E L_h\|_2
 \le C\sum_{|k|\le m}\sqrt{N^{-1}+(1+|k|)/T}
          +C\sum_{|k|>m}e^{-c|k|}=o(1)
\]
in the iterated limit $n\to\infty$, $m\to\infty$.
Conditional Jensen now gives \eqref{eq:chconcentration}.
Theorem~\ref{t:character} yields the cumulant condition in
\eqref{eq:gclass}. All arguments hold for arbitrary admissible
sequences and hence uniformly.
\hfill$\square$

\subsection{Proof of Corollary~\ref{c:clip}}

Write $B=Q/s^2$, $D=K/s^2$, $\widehat B=\widehat Q/s^2$ and
$\widehat D=\widehat K_0/s^2$ for the fixed-dimensional matrices.
Let $D_c=\widehat K_{\rm c}/s^2$. With the spectral function
$\psi$ defined before Corollary~\ref{c:clip},
\[
 D_c=\widehat B^{1/2}
 \psi(\widehat B^{-1/2}\widehat D\widehat B^{-1/2})
 \widehat B^{1/2},
\]
with inverse square roots taken on the range and zero elsewhere.
In fixed dimension, \eqref{eq:chconsistent} and
Theorem~\ref{t:character} give
$\|\widehat B-B\|_{\rm op}+\|\widehat D-D\|_{\rm op}=\op(1)$.

If $\lambda_{\min}(B)\ge c>0$, then
$\PP\{\lambda_{\min}(\widehat B)\ge c/2\}\to1$.
Continuous matrix functional calculus on bounded spectral intervals
and $I/2\preceq B^{-1/2}DB^{-1/2}\preceq I$ imply
\[
 D_c=B^{1/2}\psi(B^{-1/2}DB^{-1/2})B^{1/2}+\op(1)
    =D+\op(1).
\]
Alternatively, put $P=\widehat B^{1/2}\widehat B^{-1/2}$ and
$L=\widehat B^{-1/2}(\widehat K_W/s^2)\widehat B^{-1/2}$.
On the range of $P$ the whitened estimate is $I-L$. Since
$0\le1-\psi(1-x)=\min\{x,1/2\}\le x$ for $x\ge0$,
\[
 0\preceq\widehat B-D_c\preceq
 \widehat B^{1/2}L\widehat B^{1/2}=P(\widehat K_W/s^2)P.
\]
Thus when $\|K_W\|_{\max}/s^2\to0$,
\[
 \|D_c-D\|_{\rm op}\le
 \|\widehat K_W/s^2\|_{\rm op}+\|\widehat B-B\|_{\rm op}
             +\|K_W/s^2\|_{\rm op}=\op(1).
\]
In either case $\|D_c-D\|_{\rm op}=\op(1)$ uniformly.
For the coordinate class, $\|D_c-D\|_{\max}\le\|D_c-D\|_{\rm op}$.
For the contrast class,
\[
 \sup_{\|u\|_2,\|v\|_2\le1}|u'(D_c-D)v|=\|D_c-D\|_{\rm op},
 \qquad
 \sup_{\|u\|_2\le1}|u'(x-y)|=\|x-y\|_2 .
\]
Thus \eqref{eq:fgcoupling} transfers the Gaussian approximation
to both classes. The quantile argument in the proof of
Theorem~\ref{t:gb} gives the asserted width and coverage.
\hfill$\square$

\section{Inference over the full model}\label{sa:ordinary}

\subsection{A local change in the unit distribution}

Let $N=T=n$ and $f_{it}=U_i\Gamma_t$, with independent i.i.d.\ sequences
of signs. Under $\PP_\nu$, for $n>\nu^2$,
\[
 \PP_\nu(U_i=u)=\tfrac12(1+\nu u/\sqrt n),\qquad
 \PP_\nu(\Gamma_t=u)=\tfrac12,\qquad u\in\{-1,1\}.
\]
With $\mu_n=\nu/\sqrt n$, the projections and residual satisfy
\[
 Pf=0,\quad a_i=0,\quad d_t=\mu_n\Gamma_t,\quad
 w_{it}=(U_i-\mu_n)\Gamma_t.
\]
Independence and the bounded triangular-array central limit theorem give
\begin{align}
 \big(\sqrt n(\bar U-\mu_n),\sqrt n\,\bar\Gamma\big)
 &\Rightarrow (Z_1,Z_2)\sim N(0,I_2),\notag\\
 (D,W,n\fb)
 &\Rightarrow (\nu Z_2,Z_1 Z_2,(Z_1+\nu)Z_2).\label{eq:shiftlimit}
\end{align}

\begin{proposition}\label{p:failure}
Fix $0<\alpha<1$. Let $q$ be the $1-\alpha$ quantile of $|Z_1Z_2|$
and $h_n$ a measurable function of the panel and any independent
simulation draws, with the same rule and simulation law for every
$\nu$. If $nh_n\to_p q$ under $\PP_0$, then for each fixed $\nu\ne0$,
\[
 \lim_{n\to\infty}\PP_\nu\{|\fb|>h_n\}
 =\PP\{|(Z_1+\nu)Z_2|>q\}>\alpha .
\]
\end{proposition}

\begin{proof}
On the space of latent variables and independent simulation draws,
the likelihood ratio and its second moment are
\[
 L_{n,\nu}=\frac{d\PP_\nu}{d\PP_0}
  =\prod_{i=1}^n(1+\mu_n U_i),\qquad
 \E_0 L_{n,\nu}^2=(1+\nu^2/n)^n\le e^{\nu^2}.
\]
For $B_n=\{|nh_n-q|>\eps\}$, Cauchy--Schwarz gives
\[
 \PP_\nu(B_n)=\E_0[L_{n,\nu}\1_{B_n}]
 \le e^{\nu^2/2}\PP_0(B_n)^{1/2}\longrightarrow0 .
\]
Equation~\eqref{eq:shiftlimit} and continuity at $q$ prove the equality.
For $u>0$ and $a\ge0$, put $g(a,u)=\PP(|Z_1+a|>u)$.
With $\Phi$ and $\varphi$ denoting the standard normal cdf and density,
\begin{align*}
 g(a,u)&=2-\Phi(u-a)-\Phi(u+a),\\
 \partial_a g(a,u)&=\varphi(u-a)-\varphi(u+a)>0\qquad(a>0).
\end{align*}
Consequently, for $\nu\ne0$,
\[
 \PP\{|(Z_1+\nu)Z_2|>q\}
 =\E g(|\nu|,q/|Z_2|)>\E g(0,q/|Z_2|)=\alpha .
\]
\end{proof}

The cdf of $|Z_1Z_2|$ is continuous and strictly increasing on
$[0,\infty)$. If an estimated cdf converges weakly in probability
to this law under $\PP_0$, its $1-\alpha$ quantile converges to $q$.
Proposition~\ref{p:failure} therefore applies when $nh_n$ is that
estimated quantile. See also \citet[Proposition~2]{HL2}.

\subsection{Proof of Theorem~\ref{t:ordinary}}\label{sa:cover}

Apply Appendix~\ref{sa:prod} to $\F\cup(-\F)$. For a simulated process
$X^*$ and $0<p<1$, write
\[
 q_p^*(X^*)=\inf\{z:\pstar(\nk{X^*}\le z)\ge p\}.
\]
Let $p=1-\alpha$, $p_3=1-\alpha/3$ and define
\begin{align*}
 q_{\rm lin}&=q_p^*(R^*+C^*),&
 q_{\rm sep}&=\sum_{X\in\{R,C,W\}}q^*_{p_3}(X^*),\\
 J&=\1\{\hin>\kappa\lt^2\},&
 \scale h&=Jq_{\rm lin}+(1-J)q_{\rm sep}+c\hin/\lt.
\end{align*}
The symmetrized class has the same $s$ and $\hin$.
By Lemma~\ref{l:three} and the proof of Theorem~\ref{t:prod},
\[
 \E\nk S+\E\estar(\nk{R^*}+\nk{C^*})\lesssim s,\qquad
 \E\estar\nk{W^*}\lesssim 1 .
\]
Since $(1-u)q_u^*(X^*)\le\estar\nk{X^*}$, for $L>0$ we have
\begin{equation}\label{eq:widthtail}
 \PP\{\nk S+q_{\rm lin}+q_{\rm sep}>Ls\}
 \le\frac{\E\nk S+(4/\alpha)\sum_X\E\estar\nk{X^*}}{Ls}
 \le\frac{C_\alpha}{L}.
\end{equation}
Together with $\hin/s=\Op(1)$ from Lemma~\ref{l:pilot}, this proves
$\scale h/s=\Op(1)$ uniformly.

For the sum of quantiles, set
\[
 (b_R,b_C,b_W)=(s,s,1),\qquad
 (\mathcal A_R,\mathcal A_C,\mathcal A_W)
  =(\sigma(\Gamma),\sigma(U),\{\varnothing,\Omega\}).
\]
For $X\in\{R,C,W\}$ define the random cdfs
\[
 F_X(z)=\PP\{\nk X/b_X\le z\mid\mathcal A_X\},\qquad
 \widehat F_X(z)=\pstar\{\nk{X^*}/b_X\le z\}.
\]
By Lemma~\ref{l:three}, \eqref{eq:tail} and \eqref{eq:prodprob},
there is a deterministic $e_n\downarrow0$ such that, for $r_n=\lt^{-3}$,
\[
 \mathcal E_n=\bigcap_X\{F_X\sim_{r_n,e_n}\widehat F_X\},
 \qquad \sup_{P\in\mathcal P_{NT}}\PP_P(\mathcal E_n^c)=o(1).
\]
On $\mathcal E_n$, the lower bound of \eqref{eq:qsandwich} yields
$q^*_{p_3}(X^*)/b_X+r_n\ge q_{F_X}(p_3-e_n)$.
The right side is $\mathcal A_X$-measurable. Hence
\begin{align}
 \PP\{\nk X>q_{p_3}^*(X^*)+b_X r_n\}
 &\le \PP(\mathcal E_n^c)+
   \E\big[1-F_X\{q_{F_X}(p_3-e_n)\}\big]\notag\\
 &\le \PP(\mathcal E_n^c)+\alpha/3+e_n .\label{eq:threeerrors}
\end{align}
In particular, conditioning applies to the population quantile.
No independence between $X$ and its estimated quantile is required.
By Lemma~\ref{l:pilot},
\[
 \frac{(2s+1)r_n}{c\hin/\lt}
 \le \frac{3s}{c\hin\lt^2}=\op(1).
\]
Using $\nk S\le\nk R+\nk C+\nk W$ now gives
\begin{align}
 \PP\{\nk S>q_{\rm sep}+c\hin/\lt\}
 &\le\PP\{(2s+1)r_n>c\hin/\lt\}\notag\\
 &\quad+\sum_X\PP\{\nk X>q_{p_3}^*(X^*)+b_Xr_n\}\notag\\
 &\le\alpha+o(1)\qquad(P\in\mathcal P_{NT}).\label{eq:qUbound}
\end{align}

For the linear critical value suppose $s\ge\kappa\lt^2/2$.
Let $F,F_0$ be the laws, expressed as cdfs, of $\nk S/s$ and
$\nk{A+D}/s$. Let $\widehat F,\widehat F_0$ be the conditional cdfs
of $\nk{R^*+C^*}/s$ and $\nk{L^\circ}/s$.
For $u_n=\lt^{-3/2}$, \eqref{eq:diff} implies
\begin{align*}
 a_n&:=\PP\{\nk{S-A-D}>s u_n\},\qquad
 a_n^*:=\pstar\{\nk{R^*+C^*-L^\circ}>s u_n\},\\
 a_n+\E a_n^*&\lesssim (s u_n)^{-1}\lesssim\lt^{-1/2}.
\end{align*}
Consequently $F\sim_{u_n,a_n}F_0$ and
$\widehat F_0\sim_{u_n,a_n^*}\widehat F$. By Lemma~\ref{l:three}
and \eqref{eq:compose}, with probability $1-o(1)$,
\[
 F_0\sim_{r_n,e_n}\widehat F_0
 \quad\Longrightarrow\quad
 F\sim_{2u_n+r_n,\,a_n+a_n^*+e_n}\widehat F .
\]
Increase $e_n$ if needed in the first comparison. Markov's inequality
allows the final error to be replaced by the deterministic sequence
$a_n+\lt^{-1/4}+e_n=o(1)$ outside an event of probability $o(1)$.
Moreover, by Lemma~\ref{l:pilot},
\[
 \frac{\hin}s=1+\Op(\lt^{-2}+n^{-1/4}),\quad
 D_n=\frac{c\hin}{s\lt}=\op(1),\qquad
 \frac{2u_n+r_n}{D_n}=\Op(\lt^{-1/2}).
\]
Since $q_{\widehat F}(p)=q_{\rm lin}/s$, \eqref{eq:coverlower} gives
\begin{equation}\label{eq:qLbound}
 \sup_{P:\,s\ge\kappa\lt^2/2}
 \PP_P\{\nk S>q_{\rm lin}+c\hin/\lt\}\le\alpha+o(1),
\end{equation}
where the supremum is restricted to $\mathcal P_{NT}$.

To combine the bounds, set $u_X=q^*_{p_3}(X^*)$. For every sample,
\begin{align*}
 \pstar\{\nk{R^*+C^*}>u_R+u_C\}
 &\le\pstar\{\nk{R^*}>u_R\}+\pstar\{\nk{C^*}>u_C\}\\
 &\le 2\alpha/3<\alpha,\qquad
 q_{\rm lin}\le u_R+u_C\le q_{\rm sep}.
\end{align*}
If $s<\kappa\lt^2/2$, Lemma~\ref{l:pilot} gives
\[
 \PP(J=1)\le\PP\{|\hin-s|>\kappa\lt^2/2\}=o(1),
 \qquad
 \frac{|\hin-s|}{\lt^2}=\Op(\lt^{-2}+n^{-1/4}).
\]
Thus the two bounds for the selected band are
\begin{align*}
 s\ge\kappa\lt^2/2:\quad
 \PP(\phi_{NT}=1)&\le\PP\{\nk S>q_{\rm lin}+c\hin/\lt\},\\
 s<\kappa\lt^2/2:\quad
 \PP(\phi_{NT}=1)&\le\PP\{\nk S>q_{\rm sep}+c\hin/\lt\}+\PP(J=1).
\end{align*}
Taking the supremum and applying \eqref{eq:qUbound} and
\eqref{eq:qLbound} proves part (i).

For part (ii) fix $\delta>0$ and take $P\in\mathcal P_{\rm ND,NT}(\delta)$.
By \eqref{eq:nd} and Appendix~\ref{sa:fit},
\[
 \delta n\le\sup_f\{TK_a(f,f)+NK_d(f,f)\}
 \lesssim s^2\lesssim n,\qquad
 \frac{\kappa\lt^2}{s}=o(1),\quad \frac{\hin}{s}\to_p1 .
\]
In particular $\PP(J=0)=o(1)$ uniformly. This class satisfies
\eqref{eq:gclass}. Let $F_G$ be the cdf of $\nk{G_K}/s$ and set
$\beta_n=\sup_{P\in\mathcal P_{\rm ND,NT}(\delta)}
d_{\rm BL}\{\mathcal L(S/s),\mathcal L(G_K/s)\}$.
Theorem~\ref{t:character} gives $\beta_n\to0$. For
$t_n=\sqrt{\beta_n}+n^{-1}$, \eqref{eq:BLramp} and \eqref{eq:transfer} imply
\[
 \omega_F(h_n)\le\omega_{F_G}(h_n+2t_n)+2\beta_n/t_n=o(1)
 \quad\text{for every }h_n\downarrow0,
\]
uniformly by Lemma~\ref{l:ac} and the metric bound in
Appendix~\ref{sa:character}. Apply \eqref{eq:coverexact} to the
linear comparison above, with $D_n=c\hin/(s\lt)$, to get
\begin{align*}
 |\PP(\phi_{NT}=1)-\alpha|
 &\le\PP(J=0)+\left|\PP\{\nk S/s\le q_{\widehat F}(p)+D_n\}-p\right|
 =o(1),\\
 \frac{|\scale h-q_{\rm lin}|}{s}
 &\le (1-J)\frac{q_{\rm sep}}s+D_n=\op(1).
\end{align*}
The final bound uses \eqref{eq:widthtail}. This proves part (ii).
\hfill$\square$

\subsection{Proof of Corollary~\ref{c:power}}

For part~(i), put $d_m=\scale\|P-m\|_\F/s$. By the triangle inequality,
\[
 \PP_P(T_m\le h)
 \le\PP_P\!\left\{\frac{\nk S+\scale h}{s}\ge d_m\right\}.
\]
By \eqref{eq:widthtail} and Theorem~\ref{t:ordinary},
$(\nk S+\scale h)/s=\Op(1)$ uniformly over $\mathcal P_{NT}$.
Thus $d_m\to\infty$ implies $\PP_P(T_m>h)\to1$.

For part~(ii), write $\Delta_n=\sqrt N(P-m)$. Theorems~\ref{t:ep} and~\ref{t:prod} imply
\begin{align*}
 \{\sqrt N(\fb-m(f))\}_{f\in\F}
 &=\{\sqrt N(\fb-Pf)\}_{f\in\F}+\Delta_n\Rightarrow G+\Delta,\\
 \frac{R^*+C^*}{\sqrt T}
 &=\frac{R^*}{\sqrt T}+\sqrt{N/T}\,\frac{C^*}{\sqrt N}
 \quad\Rightarrow_{\!*}\quad G,
\end{align*}
where $\Rightarrow_{\!*}$ is conditional weak convergence in probability.
By \eqref{eq:acnorm} and \eqref{eq:intervalmass}, the cdf of $\nk G$
is continuous and strictly increasing on $[0,\infty)$. Hence
\[
 \frac{q_{\rm lin}}{\sqrt T}\to_p q_G,\qquad
 \sqrt N h=\frac{q_{\rm lin}}{\sqrt T}+\op(s/\sqrt T)\to_p q_G,
\]
since $s=O(\sqrt T)$. If $\PP(\nk{G+\Delta}=q_G)=0$, then
\[
 \PP_P(T_m>h)=\PP_P(\sqrt N\,T_m>\sqrt N h)
 \longrightarrow\PP\{\nk{G+\Delta}>q_G\}.
\]
\hfill$\square$

\subsection{Simulation error in the critical values}\label{sa:mcerror}

Let $\widehat F_{X,B}$ be the empirical cdf of $B$ conditionally
i.i.d.\ draws of $\nk X$, for
$X\in\mathcal X=\{\widehat G,R^*+C^*,R^*,C^*,W^*\}$.
Write $\widehat F_X$ for the corresponding conditional cdf.
The conditional Dvoretzky--Kiefer--Wolfowitz inequality gives
\[
 \pstar\left\{\max_{X\in\mathcal X}\sup_z
 |\widehat F_{X,B}(z)-\widehat F_X(z)|>t\right\}
 \le 2|\mathcal X|e^{-2Bt^2}.
\]
Thus the cdf error is $\Op(B^{-1/2})$ for $B\to\infty$. On the event
where it is at most $t$, \eqref{eq:compose} increases $e_n$ by at most
$t$ and leaves the argument shift unchanged. Take $t=B^{-1/4}$.
The samplewise ordering used in Appendix~\ref{sa:cover} also holds
for empirical quantiles since, for every $u,v$,
\[
 \frac1B\sum_{j=1}^B\1\{\nk{R_j^*+C_j^*}>u+v\}
 \le\frac1B\sum_{j=1}^B\big(\1\{\nk{R_j^*}>u\}+\1\{\nk{C_j^*}>v\}\big)
\]
when the draws are shared. Thus the coverage and power conclusions
continue to hold as $B\to\infty$.

\section{Stochastic dominance}\label{sa:sd}
\subsection{Proof of Theorem~\ref{t:sd}}

For a law $Q$ of a pair $(X,Y)$ let $Q_0=(Q_X+Q_Y)/2$ and
$H_x(z)=\1\{z\le x\}$. For any $x,y$,
\begin{align*}
 \|f_{1,x}-f_{1,y}\|_{Q,2}&\le2\|H_x-H_y\|_{Q_0,2},\\
 \|f_{2,x}-f_{2,y}\|_{Q,2}&\le |x-y| .
\end{align*}
The second inequality follows from $f_{2,x}=\int_0^x f_{1,z}\,dz$.
For $x\le y$, $\|H_x-H_y\|_{Q_0,2}^2=Q_0((x,y])$.
Partition the range of $x\mapsto Q_0([0,x])$ into intervals of
length $\delta^2/4$ and select one preimage in each occupied interval.
Using an ordinary $\delta$-grid for the second class gives
\[
 N(\delta,\F_1,L^2(Q))\le 2+\lceil4/\delta^2\rceil,\qquad
 N(\delta,\F_2,L^2(Q))\le 2+\lceil1/\delta\rceil.
\]
Each class contains zero and has envelope one. Rational thresholds
in $[0,1]$ form a pointwise determining set by right continuity.
Thus Assumption~\ref{a:vc} holds for each order. It holds for
the union as well, since
\[
 N(\delta,\F_1\cup\F_2,L^2(Q))
 \le\sum_{j=1}^2 N(\delta,\F_j,L^2(Q)).
\]

Fix $j$ and either pair $(h_j,\mathcal A_{j,NT})$. Write
$E_j=\sup_x|\widehat\mu_j(x)-\mu_j(x)|$ and $M_j=\sup_x\mu_j(x)$.
If $x\in\widehat{\mathcal V}_j\setminus\mathcal V_j(P)$, then
$\widehat\mu_j(x)-\mu_j(x)>h_j$. Consequently,
\begin{align*}
 \sup_{P\in\mathcal A_{j,NT}}
     \PP_P\{\widehat{\mathcal V}_j\nsubseteq\mathcal V_j(P)\}
 &\le\sup_{P\in\mathcal A_{j,NT}}\PP_P(E_j>h_j)
 \le\alpha+o(1).
\end{align*}
The second inequality follows from Theorem~\ref{t:gb} for
$(h_G,\mathcal G_{NT})$ and Theorem~\ref{t:ordinary} for
$(h,\mathcal P_{NT})$. If $\mathcal V_j(P)=\varnothing$, then
$\{\widehat{\mathcal V}_j\nsubseteq\mathcal V_j(P)\}
=\{\widehat{\mathcal V}_j\ne\varnothing\}$, which gives the
second assertion.

Finally, on $\{\widehat{\mathcal V}_j=\varnothing\}$ we have
$M_j\le\sup_x\widehat\mu_j(x)+E_j\le h_j+E_j$. Hence
\[
 \PP_P\{\widehat{\mathcal V}_j=\varnothing\}
 \le\PP_P\!\left\{
 \frac{\scale(E_j+h_j)}{s_j}\ge\frac{\scale M_j}{s_j}
 \right\}.
\]
By \eqref{eq:widthtail} applied to $\F_j$ and the half-width
bounds in Theorems~\ref{t:gb} and~\ref{t:ordinary},
$\scale(E_j+h_j)/s_j=\Op(1)$ uniformly over $\mathcal A_{j,NT}$.
The right side tends to zero along every sequence with
$\scale M_j/s_j\to\infty$.

For joint inference let $h_{\cup}$ be the common half-width on
$\F_1\cup\F_2$ and compute both reported sets with this half-width.
Then
\[
 \bigcup_{j=1}^2
 \{\widehat{\mathcal V}_j\nsubseteq\mathcal V_j(P)\}
 \subseteq \{\max(E_1,E_2)>h_{\cup}\}.
\]
The uniform bound follows from Theorem~\ref{t:gb} or
Theorem~\ref{t:ordinary} applied to the union.
\hfill$\square$

\Needspace{23\baselineskip}
\subsection{Reduction to observed thresholds}

Let $0=x_0<\dots<x_K=1$ consist of the distinct observed outcomes
and endpoints. For $x_k\le x<x_{k+1}$ put
$u=(x-x_k)/(x_{k+1}-x_k)$ and let $e_k$ denote the $k$th coordinate
vector, indexing from zero. Define
\[
 b_1(x)=e_k,\quad b_2(x)=(1-u)e_k+u e_{k+1},\qquad
 b_1(1)=b_2(1)=e_K .
\]
For either order and each observed cell,
$f_{j,x}(Z_{it})=\sum_k b_{j,k}(x) f_{j,x_k}(Z_{it})$.
Every centered observation and every bootstrap draw is linear in
these values. Thus, for $X=\widehat\mu_j,R^*,C^*,W^*$ indexed by
$x$ within order $j$,
\[
 X(x)=b_j(x)'X_{\rm grid},\qquad
 \sup_x X(x)=\max_k X(x_k),\quad
 \sup_x|X(x)|=\max_k|X(x_k)|.
\]
Convexity of the Euclidean norm gives the same reduction for both
suprema in \eqref{eq:scale}.

Fix $j$ and write $b=b_j$. For a feasible grid matrix $M$ define
$M^e(x,y)=b(x)'M b(y)$. The empirical kernels $\widehat Q$ and
$\widehat K_0$ have this same extension by bilinearity. For any
finite list of indices $y_1,\ldots,y_l$, let $B$ have rows $b(y_i)'$.
Then, with the subscript $g$ denoting grid restrictions,
\begin{align*}
 B\widehat Q_g B'/2&\preceq BMB'\preceq B\widehat Q_g B',\\
 \sup_{x,y}|M^e(x,y)-\widehat K_0(x,y)|
 &=\max_{k,l}|M_{kl}-\widehat K_0(x_k,x_l)|.
\end{align*}
The second equality uses $b(x)\ge0$, $\sum_k b_k(x)=1$ and
$b(x_k)=e_k$. Conversely, a feasible kernel restricts to a feasible
grid matrix. The two minima in \eqref{eq:fit} therefore coincide.
For $Z\mid\text{data}\sim N(0,M)$ at a minimizing $M$, the version
$\widehat G(x)=b(x)'Z$ satisfies $\sup_x|\widehat G(x)|=\max_k|Z_k|$.
For the union class, index the grid by $(j,x_k)$ and replace
$b(x)$ by the vector with $b_j(x)$ in block $j$ and zeros in the
other block. Its entries remain nonnegative and sum to one, so
the same argument applies. Population violations may occur
between observed thresholds.
\end{document}